\documentclass[11pt]{article}
\usepackage[margin=1in]{geometry}
\usepackage{amsmath,amssymb}
\usepackage{graphicx}
\usepackage{booktabs}
\usepackage{float}
\usepackage{hyperref}
\usepackage{xcolor}
\usepackage{tikz}
\usetikzlibrary{arrows.meta,positioning,fit,backgrounds}

\title{\textbf{A Multi-GPU Study of 2D Operator Dynamics:\\ Timing, Autocorrelation, and Pauli Weight}}

\author{Paolo D'Alberto\thanks{Developed in collaboration with Claude (Anthropic).}\\
  \texttt{paolo.dalberto@amd.com}\\
  Advanced Micro Devices, Inc.
}
\date{}

\begin{document}
\maketitle

\begin{abstract}
Simulating the dynamics of an operator on a two-dimensional lattice is a compromise among
memory, speed, and the accuracy of the observables we want to compute and, eventually,
measure in practice. We use tensor networks and our own GPU-native implementation to
investigate three things: the performance available from the several GPUs of a single
node, the role of the precision of the linear-algebra routines, and the numerical quirks
and pitfalls that appear as the lattice grows toward the scale of today's largest quantum
processors, about a thousand qubits.
A mixed-precision SVD and QR make a step about $5\times$ faster on one card and closer to
double precision; two and three cards add about $1.7\times$ and $2.5\times$.
We follow lattices of up to $21\times21$ sites for tens of Trotter steps
($\epsilon=0.1$), and 1024 qubits for a short perturbed-coupling scan.
Where the estimate of the Pauli weight fails, the simulation shows it from the inside: the
weight map jumps in one step while the autocorrelation stays smooth. Exact contractions
on strips of two to five rows show that the exact weight of the stored state has no
jump, and we trace ours to two causes:
a shortcut of the estimate, which keeps only the diagonal terms of the sum and whose
exact value goes wrong on
a lattice with loops, and our restart of a few messages, which moved the belief
propagation
onto it. With the messages kept the jump is gone. What remains is a quiet difference
between the belief propagation with vector messages and the one with matrix messages,
which we measure and leave open.
\end{abstract}

\section{Introduction}

\begin{figure}[H]
\centering
\includegraphics[width=0.85\linewidth]{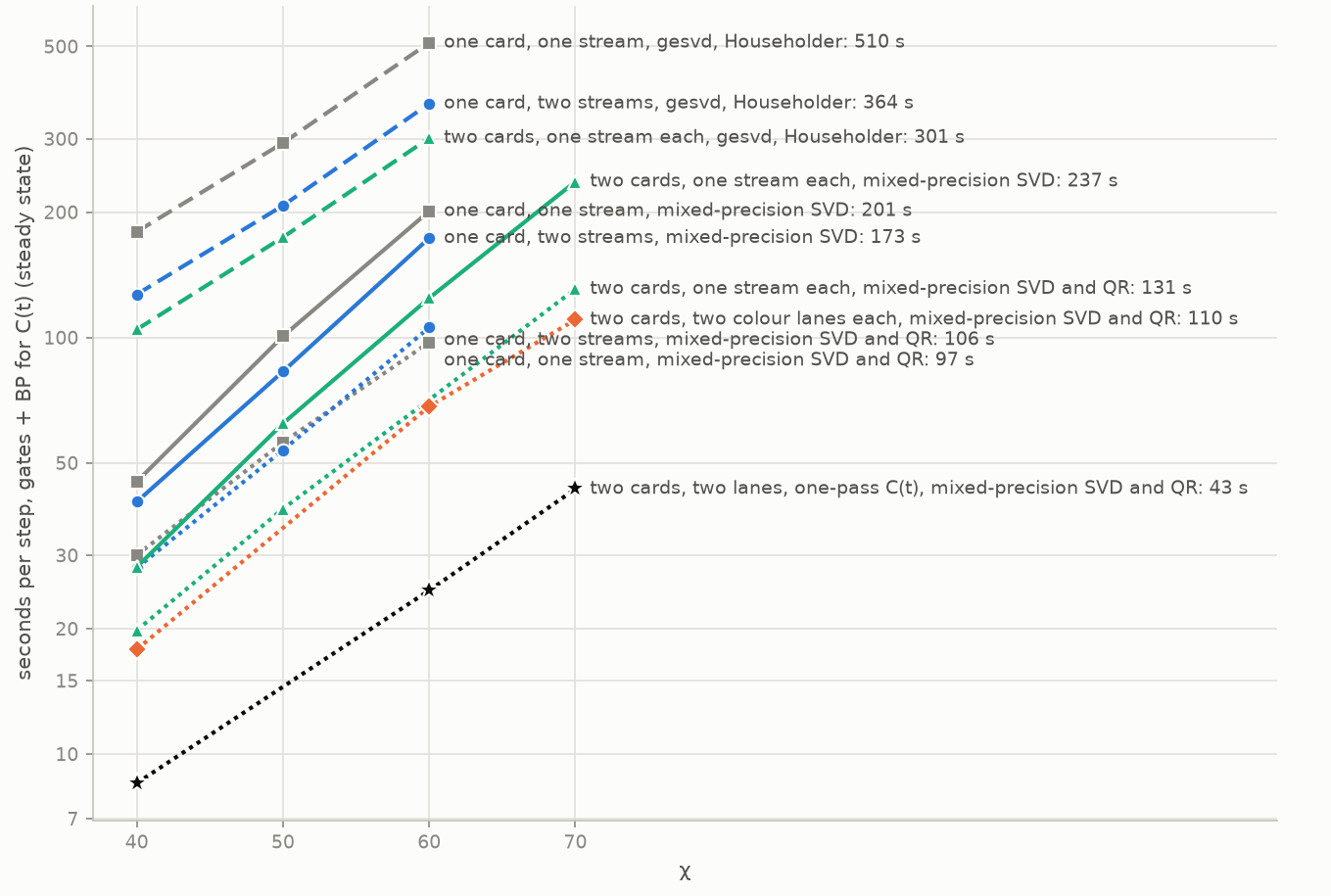}
\caption{Time of one step on the $11\times11$ lattice against the bond dimension. Dashed
lines: library SVD and Householder QR in single precision. Solid: mixed-precision SVD.
Dotted: mixed-precision SVD and QR. Markers give the layout: one card with one stream
(squares) or two (circles), two cards (triangles, diamonds). Stars: the same with the
single-pass code for $C(t)$.}
\label{fig:steptime}
\end{figure}

This paper presents one observation. We took the physics of an operator evolving on a
lattice, wrote GPU code that implements it faithfully (to the best of our knowledge), and
then made it faster at three levels, checking at each level what the answer is and whether
it changed. Figure~\ref{fig:steptime} is the summary: each line is the time of one step of
the simulation, and each level moves the line down.

The largest gain comes from the linear algebra. A step is a sequence of two-qubit gates,
and the cost of a gate is dominated by two factorizations, an SVD and a QR
(Figure~1 of \cite{dalberto2026ising} describes the computation of a gate step by step).
When their Gram matrices are computed in double precision, with the state kept in single
precision, a step is about five times faster on one card and the result is closer to a
double-precision run. The second level is the number of cards: the lattice is cut into
strips, one strip per GPU, and the strips advance in parallel. Two and three cards add
about $1.7\times$ and $2.5\times$, and they add memory, which is what limits the bond
dimension. The third level is inside a card, where independent gates run on concurrent
streams to keep the GPU busy; this pays with the slow routines and adds little once the
factorizations are fast.

The software does not depend on the lattice, and it runs heavy-hex, square and cubic
grids. We choose the square lattice because it is the intermediate case in three respects.
In memory, a site tensor takes $4\chi^4$ numbers, against $4\chi^3$ on the heavy-hex
lattice and $4\chi^6$ on the cubic one: large enough to be a real constraint, small enough
to reach interesting bond dimensions $\chi$. In physics, the wave of the operator is not
trivial: it spreads in two directions, and the loops of the lattice, as we shall see, are
where an estimate that is exact on a tree goes wrong. And in continuity with our earlier work, which studied the
same lattice sizes on a single GPU with much larger memory \cite{dalberto2026ising}: here
a node of smaller cards reaches them, with the kicked circuit of Section~\ref{sec:model}
in place of the transverse-field Ising model used there.

Speed is worth having only if the answer is right, so the same runs are our evidence on
accuracy. We follow two observables: the autocorrelation $C(t)$ of the source operator,
and the Pauli weight $n(v,t)$, the weight of the evolved operator on the strings that act
on site $v$ \cite{nahum2018operator,Swingle2016Measuring}. They are computed from the same
state by two different contractions, so each can be used to check the other: $n$ at the
source can never be smaller than $C(t)^2$, and a jump in one that the other does not share
is a warning. The Pauli weight also draws the wave, and it is the input of a scan that
finds a faulty coupling on a 1024-qubit lattice \cite{dalberto2026tomography}.

The paper follows that order. Section~\ref{sec:method} states the model completely and
describes the simulator. Section~\ref{sec:perf} gives the time
of a step by algorithm, by number of cards and by number of streams. Section~\ref{sec:ct}
shows that $C(t)$ is the same on one, two and three cards, and where it is not yet
converged in the bond dimension. Section~\ref{sec:nvt} is about a failure: on the square
lattice the estimate of $n(v,t)$ breaks down after a few tens of steps; we show how a run
reveals it by itself, its two causes, found with exact contractions on narrow strips,
and what separates the two belief propagations once the failure is removed.
Section~\ref{sec:seismic} applies the code to a scan that finds a faulty coupling on 1024
qubits in about 1~minute, and measures how often it names the right bond. Every number comes from one
node with three AMD Instinct\texttrademark{} MI100 accelerators of 32~GB each, which we call
cards for short.

\section{The model and the simulator}
\label{sec:method}

Two things have to be fixed before any number can be read: the dynamics we simulate and the
way the program represents them. The first is stated completely, gate by gate, so that the
results can be reproduced with any other code. The second explains where the time and the
memory go; its details are in \cite{dalberto2026ising}.

\subsection{The model}
\label{sec:model}

We follow an operator on an $N_y\times N_x$ square lattice with open boundaries. It starts
as the Pauli matrix $Z$ at one site, the source $c$, and it advances in discrete steps:
\begin{equation}
O(t+1)=S\,O(t)\,S^\dagger,\qquad O(0)=Z_c .
\label{eq:evolution}
\end{equation}
The unitary $S$ is the same at every step. We call one application of it a \emph{Trotter
step}, and the whole model is the definition of $S$.

A Trotter step applies a two-qubit gate $U_b$, the \emph{bond gate}, on every
nearest-neighbor bond $b$, and then a one-qubit rotation, the \emph{kick}, on every site.
The bond gates do not all commute, so their order has to be fixed. The bonds are divided
into four classes such that two bonds of a class share no site, and the classes are
applied one after the other:
\begin{equation}
S \;=\; K\;\prod_{b\in 3}U_b\;\prod_{b\in 2}U_b\;\prod_{b\in 1}U_b\;\prod_{b\in 0}U_b ,
\qquad K=\bigotimes_v R_x(2\phi).
\label{eq:step}
\end{equation}
Class 0 holds the horizontal bonds $(r,c)$--$(r,c+1)$ with $c$ even, class 1 those with
$c$ odd, class 2 the vertical bonds $(r,c)$--$(r+1,c)$ with $r$ even, and class 3 those
with $r$ odd. Here and below $R_x(\theta)=e^{-i\theta X/2}$, $R_y(\theta)=e^{-i\theta Y/2}$
and $R_{zz}(\theta)=e^{-i\theta\,Z\otimes Z/2}$, with $X$, $Y$, $Z$ the Pauli matrices.

The bond gate is a rotation generated by $XX+YY$ followed by one generated by $ZZ$:
\begin{equation}
U_b \;=\; -\,\exp\!\Bigl[\,i\,\tfrac{J\epsilon}{2}\,(XX+YY)\Bigr]\;
          \exp\!\Bigl[\,i\,\tfrac{J}{2}\,ZZ\Bigr].
\label{eq:closed}
\end{equation}
It has two parameters, the coupling $J$ and the step $\epsilon$, and the step multiplies
the $XX$ and $YY$ angles only. We use $J=1$ on every bond and $\epsilon=0.1$, that is an
$XX+YY$ rotation of angle 0.1 and a $ZZ$ rotation of angle 1, and a kick of angle
$2\phi=0.9\pi$. Read as a time step of length $\epsilon$, Eq.~\eqref{eq:closed} is the
evolution under an XXZ bond, $h_b=-\tfrac{J}{2}\,[XX+YY+\Delta\,ZZ]$, with anisotropy
$\Delta=1/\epsilon=10$, so we call the model the kicked XXZ circuit. It is the circuit of
\cite{dalberto2026tomography}, where the gate is not written out.

On a device, and in our program, the bond gate is not given in that form: it is the
product of four groups of native gates,
\begin{equation}
U_b = G_4(\delta)\,G_3(\alpha)\,G_2(\alpha)\,G_1,\qquad \alpha=-J\epsilon,\quad \delta=-J ,
\label{eq:bond}
\end{equation}
\begin{align*}
G_1 &= \bigl[R_x(\pi)\,R_y(\tfrac{\pi}{2})\bigr]\otimes\bigl[R_y(-\tfrac{\pi}{2})\,R_x(-\pi)\bigr],\\
G_2(\alpha) &= \bigl[R_x(-\tfrac{\pi}{2})\,R_y(\tfrac{\pi}{2})\bigr]\otimes
               \bigl[R_x(-\tfrac{\pi}{2})\,R_y(\tfrac{\pi}{2})\bigr]\; R_{zz}(\alpha),\\
G_3(\alpha) &= \bigl[R_x(-\tfrac{\pi}{2})\otimes R_x(-\tfrac{\pi}{2})\bigr]\; R_{zz}(\alpha),\\
G_4(\delta) &= R_{zz}(\delta),
\end{align*}
where a tensor product is first qubit $\otimes$ second qubit and the rightmost factor
acts first. Equations~\eqref{eq:closed} and~\eqref{eq:bond} are the same matrix, for every
$J$ and $\epsilon$; the minus sign in Eq.~\eqref{eq:closed} is a global phase and drops
out of $U_b\,O\,U_b^\dagger$.

For the purposes of this paper the exact form of the model weighs little. The same
dynamics can be written in more than one way, as a Hamiltonian with a kick or as a
sequence of native gates, and a slightly different but equally valid choice of angles
would serve as well. What we measure does not hinge on it: the cost of a gate is set by
the shapes of the tensors, that is by the bond dimension and the degree of the lattice,
and the accuracy of the factorizations by the matrices they are given, not by the angles
of the gate. The specification decides how fast the bonds fill and what the observables
are; it is given in full so that the numbers can be reproduced, not because the
conclusions on time and precision depend on it.

The order of the classes is part of the model, not a detail of the discretization. Gates
on two bonds that share a site commute when both are $ZZ$ rotations and fail to commute
only at order $\epsilon^2$ when both are $XX+YY$ rotations, but a $ZZ$ rotation (angle $J$)
and an $XX+YY$ rotation (angle $J\epsilon$) fail to commute at order $\epsilon$, the order
of the transfer itself. The effect is visible: after the first step the neighbor of the
source whose bond fires first holds a Pauli weight of $0.019$, and the next ones $0.033$,
$0.047$ and $0.060$, whatever their direction; with the vertical classes first the picture
is rotated exactly. The difference fades in a few steps (2\% at 1~hop after 3
steps).

From this operator we report two observables. To define them we expand $O(t)$ in Pauli
strings. A \emph{Pauli string} is a product $P=P_1\otimes P_2\otimes\dots\otimes P_N$ with
one matrix $P_v\in\{I,X,Y,Z\}$ for each of the $N$ sites, where $\otimes$ is the Kronecker
product. There are $4^N$ of them, and every operator on the lattice is a sum over all of
them, each with one coefficient. For the lattices of this paper that is $4^{441}$ to
$4^{1024}$ coefficients, and neither they nor the $2^N\times2^N$ matrix are ever written
down. The tensor-network approach is designed for exactly this purpose: it holds the
coefficients in compressed form and returns the few numbers we ask for, the observables,
without forming the sum (Section~\ref{sec:sim}). The expansion below is therefore a
definition and not a computation:
\begin{equation}
O(t)=\sum_{P} c_P(t)\,P,\qquad c_P(t)=2^{-N}\,\mathrm{Tr}\bigl[P\,O(t)\bigr],\qquad
\sum_P c_P(t)^2=1 .
\label{eq:expansion}
\end{equation}
The coefficients are real because $O(t)$ is Hermitian, and their squares add up to one
because $O(t)^2$ is the identity. The square $c_P^2$ is thus the weight of the string $P$
in the operator, and the two observables are
\begin{equation}
C(t)=2^{-N}\,\mathrm{Tr}\bigl[O(t)\,Z_c\bigr],\qquad
n(v,t)=\sum_{P:\;P_v\neq I} c_P(t)^2 .
\end{equation}
The \emph{autocorrelation} $C(t)$ is the coefficient of the one string that is $Z$ at the
source and the identity elsewhere, the string the operator started from. The \emph{Pauli
weight} $n(v,t)$ is the total weight of the strings that are not the identity at site
$v$. The two are tied by $n(c,t)\ge C(t)^2$. Replacing every gate by its inverse gives the
complex-conjugate circuit and the same $C(t)$ and $n(v,t)$, so the sign convention of the
angles is immaterial.

As a check for anyone who implements Eqs.~\eqref{eq:evolution}--\eqref{eq:bond}, the first
2~steps can be computed exactly on the 13 sites within 2~hops of a source with four
neighbors: $C(1)=-0.913704$ and $C(2)=+0.827008$. The simulator gives $-0.913704$ and
$+0.826859$ at cutoff $\tau=10^{-3}$.

\subsection{The simulator}
\label{sec:sim}

The simulator stores the operator $O(t)$ in compressed form, as a tensor network with the
shape of the lattice, and does three things with it: it applies the gates of a Trotter
step, it reads the two observables, and it distributes the work over the cards.

The coefficients $c_P$ of Eq.~\eqref{eq:expansion} are held by one tensor per site. We
label a string by the matrices it has at the sites, $P\leftrightarrow(p_1,\dots,p_N)$ with
$p_v\in\{I,X,Y,Z\}$. The \emph{site tensor} $\psi_v$ has a Pauli index
$p_v\in\{I,X,Y,Z\}$ and one index for each bond of the site, left, right, up and down,
$i_L,i_R,i_U,i_D\in\{1,\dots,\chi_b\}$ with $\chi_b\le\chi$; a site on the boundary has
fewer, and the four bonds of an interior site are one of each class of
Eq.~\eqref{eq:step}. The coefficients are the contraction of the site tensors over the
bond indices, the index $i_R$ of a site being the index $i_L$ of its right neighbor and
$i_D$ the $i_U$ of the site below:
\begin{equation}
c_{p_1\dots p_N}=\sum_{\text{bond indices}}\;\prod_{v}\psi_v\bigl[i_L,i_R,i_U,i_D;\,p_v\bigr].
\label{eq:tn}
\end{equation}
An interior site takes $4\chi^4$ numbers, and this is the memory that limits $\chi$. Each
bond $b$ also carries a \emph{bond vector} $\lambda_b$ of length $\chi_b$, which is of a
different kind. It is not a set of coefficients of the operator but the list of singular
values kept by the last gate on that bond, normalized:
\begin{equation}
\lambda_b[i]\ge 0,\qquad \sum_{i=1}^{\chi_b}\lambda_b[i]^2=1 .
\end{equation}
Singular values are non-negative by definition, so the signs of the operator are all in
the site tensors. The bond vector starts at $\lambda_b=(1)$ and plays the role of the
gauge \cite{dalberto2026ising}.

A bond gate acts on the two site tensors of its bond and renews the bond vector. The
computation is written out in Section~\ref{sec:gate}, where its cost is the subject; here
it is enough to know two things. Bonds of the same class share no site, so their gates
are independent and can run at the same time. And a gate is where the simulation
approximates: it keeps at most $\chi$ singular values on its bond, the \emph{bond
dimension}, and drops those below a fraction $\tau$ of the largest, the \emph{cutoff}.
These two are parameters of the simulation and not of the model; Table~\ref{tab:params}
lists them next to the three of Section~\ref{sec:model}, as a reminder.

\begin{table}[H]
\centering
\begin{tabular}{lll}
\toprule
Symbol & Meaning & Value in this paper \\
\midrule
$J$ & coupling of a bond & 1 on every bond \\
$\epsilon$ & Trotter step, the angle of the $XX+YY$ rotation in units of $J$ & 0.1 \\
$2\phi$ & angle of the kick & $0.9\pi$ \\
\midrule
$\chi$ & bond dimension, the largest number of singular values kept & 10 to 70, as stated \\
$\tau$ & truncation cutoff, relative to the largest singular value & $10^{-3}$ \\
\bottomrule
\end{tabular}
\caption{The three parameters of the model (Section~\ref{sec:model}) and the two of the
simulation.}
\label{tab:params}
\end{table}

The observables are read once per step, after the kick, each by a \emph{belief
propagation} (BP) on the tensors of Eq.~\eqref{eq:tn}
\cite{alkabetz2021tensor,tindall2023gauging}. A site receives one message, a
vector, along each of its bonds, $\mu^{\rm in}_{v,d}$ with $d\in\{L,R,U,D\}$, and sends one
back along each; what a site sends to the right is what its right neighbor receives from
the left, and so on. For the autocorrelation the Pauli index is fixed to $p^\ast_v=Z$ at
the source and $I$ elsewhere, and the message sent to the right is
\begin{equation}
\mu^{\rm out}_{v,R}[i_R]\;\propto\;\sum_{i_L,i_U,i_D}\psi_v[i_L,i_R,i_U,i_D;\,p^\ast_v]\;
\mu^{\rm in}_{v,L}[i_L]\,\mu^{\rm in}_{v,U}[i_U]\,\mu^{\rm in}_{v,D}[i_D],
\label{eq:ctbp}
\end{equation}
with the roles exchanged for the other three directions. When the messages no longer
change,
\begin{equation}
C(t)=\frac{\prod_v s_v}{\prod_b z_b},\qquad
s_v=\sum_{i_L,i_R,i_U,i_D}\psi_v[i_L,i_R,i_U,i_D;\,p^\ast_v]\prod_{d}\mu^{\rm in}_{v,d}[i_d],
\end{equation}
where $z_b=\sum_i \mu_{b}^{\rightarrow}[i]\,\mu_{b}^{\leftarrow}[i]$ is the overlap of the
two messages that travel along bond $b$ in opposite directions. For the Pauli weight the
tensors enter squared and the Pauli index is summed:
\begin{equation}
m^{\rm out}_{v,R}[i_R]\;\propto\;\sum_{p}\sum_{i_L,i_U,i_D}\psi_v[i_L,i_R,i_U,i_D;\,p]^2\;
m^{\rm in}_{v,L}[i_L]\,m^{\rm in}_{v,U}[i_U]\,m^{\rm in}_{v,D}[i_D],
\label{eq:normbp}
\end{equation}
\begin{equation}
n(v,t)=\frac{\sum_{p\ne I} w_v(p)}{\sum_{p} w_v(p)},\qquad
w_v(p)=\sum_{i_L,i_R,i_U,i_D}\psi_v[i_L,i_R,i_U,i_D;\,p]^2\prod_{d}m^{\rm in}_{v,d}[i_d].
\end{equation}
The messages $m$ are non-negative by construction, while the $\mu$ can change sign.

Equation~\eqref{eq:normbp} contains two approximations, and they must be kept apart. The
first is the BP itself, which is exact on a lattice without loops; with loops its fixed
point is an approximation and need not be unique \cite{yedidia2005constructing}. The
second is the \emph{diagonal approximation}. The weight $\sum_P c_P^2$ is the contraction
of two copies of the network of Eq.~\eqref{eq:tn} joined at their Pauli indices, the
\emph{double layer}, in which the two copies carry separate bond indices $i_b$ and
$i'_b$. The diagonal approximation keeps only the terms with $i_b=i'_b$ on every bond,
the diagonal ones, which is what squaring the tensors entry by entry in
Eq.~\eqref{eq:normbp} does. The terms dropped vanish when the bond vectors are a
canonical gauge, which holds on a lattice without loops. On a lattice with loops the gauge
is canonical only approximately, and the diagonal approximation is then a surrogate for
the double layer. It is the cheaper of the two, and it is what our programs have used so far.
A BP on the double layer itself has a $\chi\times\chi$ matrix for a message
\cite{alkabetz2021tensor},
\begin{equation}
M^{\rm out}_{v,R}[i_R,i'_R]\;\propto\;\sum_{p}\;\sum_{\substack{i_L,i_U,i_D\\ i'_L,i'_U,i'_D}}
\psi_v[i_L,i_R,i_U,i_D;\,p]\;\psi_v[i'_L,i'_R,i'_U,i'_D;\,p]\;
\prod_{d\in\{L,U,D\}}M^{\rm in}_{v,d}[i_d,i'_d],
\label{eq:fullbp}
\end{equation}
and Eq.~\eqref{eq:normbp} is this update with every message forced to be diagonal. We
call the two the \emph{$\chi$ BP} and the \emph{$\chi\times\chi$ BP}, after the size
of their messages, and Section~\ref{sec:nvt} shows what the difference costs.

With several cards the lattice is cut into horizontal \emph{strips}, one per card. The row
at a cut is stored on both sides: the strip above evolves it for three of the classes and
the strip below for the fourth, and it is copied across after each. During the BPs the
strips exchange the messages of the cut bonds after every sweep. Where to cut is an option
of a program generator, while the algorithms (SVD, QR, streams) are run-time flags of the
generated program.

A run of a few steps does not need memory where the operator cannot arrive. In that case
a bond gets its full dimension $\chi$ only if one of its ends is within
$\lfloor v_{\rm hop}\,T\rfloor$ hops of a source, with $T$ the number of steps and
distances counted on the whole lattice, across the cuts \cite{liebrobinson1972}; the
other bonds stay at dimension 1 and their gates are skipped. We call this the
\emph{light-cone allocation}.

A word on the notation of this section, which is pedantic and precise where it could have
been concise. We chose precision because the observables determine what we measure from
the simulation, and the reader should be able to see exactly what is computed. The
following sections use a lighter and more natural formalism.

\section{Performance}
\label{sec:perf}

We observe the effect of several optimizations and present them by weight. The most
significant is the selection of the algorithms, and in particular of the SVD and the QR,
because these two factorizations dominate the execution time of a gate. Then come the
number of cards and, last, the streams within a card. Times are for one step late in the
run, when the time per step has settled (in Table~\ref{tab:scaling} the mean of steps
26--40).

\subsection{The computation of a gate}
\label{sec:gate}

Take a bond $b$ between two interior sites $v$ and $w$, with gate matrix $G$ (the
$16\times16$ real matrix that represents $O\mapsto U_b\,O\,U_b^\dagger$ on the Pauli
indices of the two sites). The site tensor $\psi_v[i_L,i_R,i_U,i_D;\,p]$ of
Section~\ref{sec:sim} has one index per bond. For a gate only one distinction among them
matters, the bond the gate acts on and the other three, so we regroup the indices: $s$ is
the index of bond $b$, which the two tensors share, $e=(e_1,e_2,e_3)$ collects the three
other bond indices of $v$, and $f=(f_1,f_2,f_3)$ those of $w$. Thus $\psi_v[e,s;\,p]$ is
the same tensor as $\psi_v[i_L,i_R,i_U,i_D;\,p]$ with its indices reordered; for a
horizontal bond with $v$ on the left, $s=i_R$ and $e=(i_L,i_U,i_D)$ for $v$, and $s=i_L$
and $f=(i_R,i_U,i_D)$ for $w$. We write $\lambda_{v,k}$ for the bond vector of the $k$-th
other bond of $v$, and $p$ and $q$ for the Pauli indices of $v$ and $w$. The gate is
seven steps; all sizes are for bonds at their largest dimension $\chi$.

\begin{enumerate}
\item \emph{Absorb.} The vectors of the other bonds are multiplied into the tensors:
\begin{equation}
\tilde\psi_v[e,s;\,p]=\psi_v[e,s;\,p]\,\prod_{k=1}^{3}\sqrt{\lambda_{v,k}[e_k]},\qquad
\tilde\psi_w[f,s;\,q]=\psi_w[f,s;\,q]\,\prod_{k=1}^{3}\sqrt{\lambda_{w,k}[f_k]} .
\end{equation}
\item \emph{QR.} After step 1, $\tilde\psi_v$ is still a tensor with five indices: three
other bonds, the bond of the gate and the Pauli index. A factorization needs a matrix, so
the five indices are grouped into two, without changing any entry: the triple
$(e_1,e_2,e_3)$ numbers the $\chi^3$ rows and the pair $(s,p)$ the $4\chi$ columns. That
matrix is factorized:
\begin{equation}
\begin{aligned}
\tilde\psi_v[e,s;\,p]&=\sum_{r}Q_v[(e_1,e_2,e_3),r]\;R_v[r,(s,p)],\\
\tilde\psi_w[f,s;\,q]&=\sum_{r'}Q_w[(f_1,f_2,f_3),r']\;R_w[r',(s,q)],
\end{aligned}
\end{equation}
with $Q\in\mathbb{R}^{\chi^3\times4\chi}$ and $R\in\mathbb{R}^{4\chi\times4\chi}$.
\item \emph{Bond matrix.} The two triangular factors are contracted over the bond:
\begin{equation}
\Theta[(r,p),(r',q)]=\sum_{s}R_v[r,(s,p)]\;R_w[r',(s,q)],\qquad
\Theta\in\mathbb{R}^{16\chi\times16\chi}.
\end{equation}
\item \emph{Gate.} $G$ acts on the two Pauli indices:
\begin{equation}
\Theta'[(r,p'),(r',q')]=\sum_{p,q}G[(p',q'),(p,q)]\;\Theta[(r,p),(r',q)].
\end{equation}
\item \emph{SVD and truncation.} $\Theta'=U\,S\,V^{\!\top}$. We keep the $\chi'\le\chi$
largest singular values with $S_i\ge\tau S_1$, and the new vector of the bond is
$\lambda_b=S/\lVert S\rVert$.
\item \emph{Rebuild.} With the kept columns of $U$ and $V$, reshaped so that the new bond
index and the Pauli index are columns,
\begin{equation}
\tilde\psi'_v = Q_v\,\bigl(U\sqrt{\lambda_b}\bigr),\qquad
\tilde\psi'_w = Q_w\,\bigl(V\sqrt{\lambda_b}\bigr).
\end{equation}
\item \emph{Release.} The vectors absorbed in step 1 are divided out again, which gives
the new $\psi_v$ and $\psi_w$.
\end{enumerate}

Figure~\ref{fig:pipeline} places the gate inside one step and names the routine that
executes each part; it is adapted from the pipeline figure of \cite{dalberto2026ising}.

\newcommand{\sw}[1]{\\[1pt]{\color{gray!60}\footnotesize\ttfamily #1}}
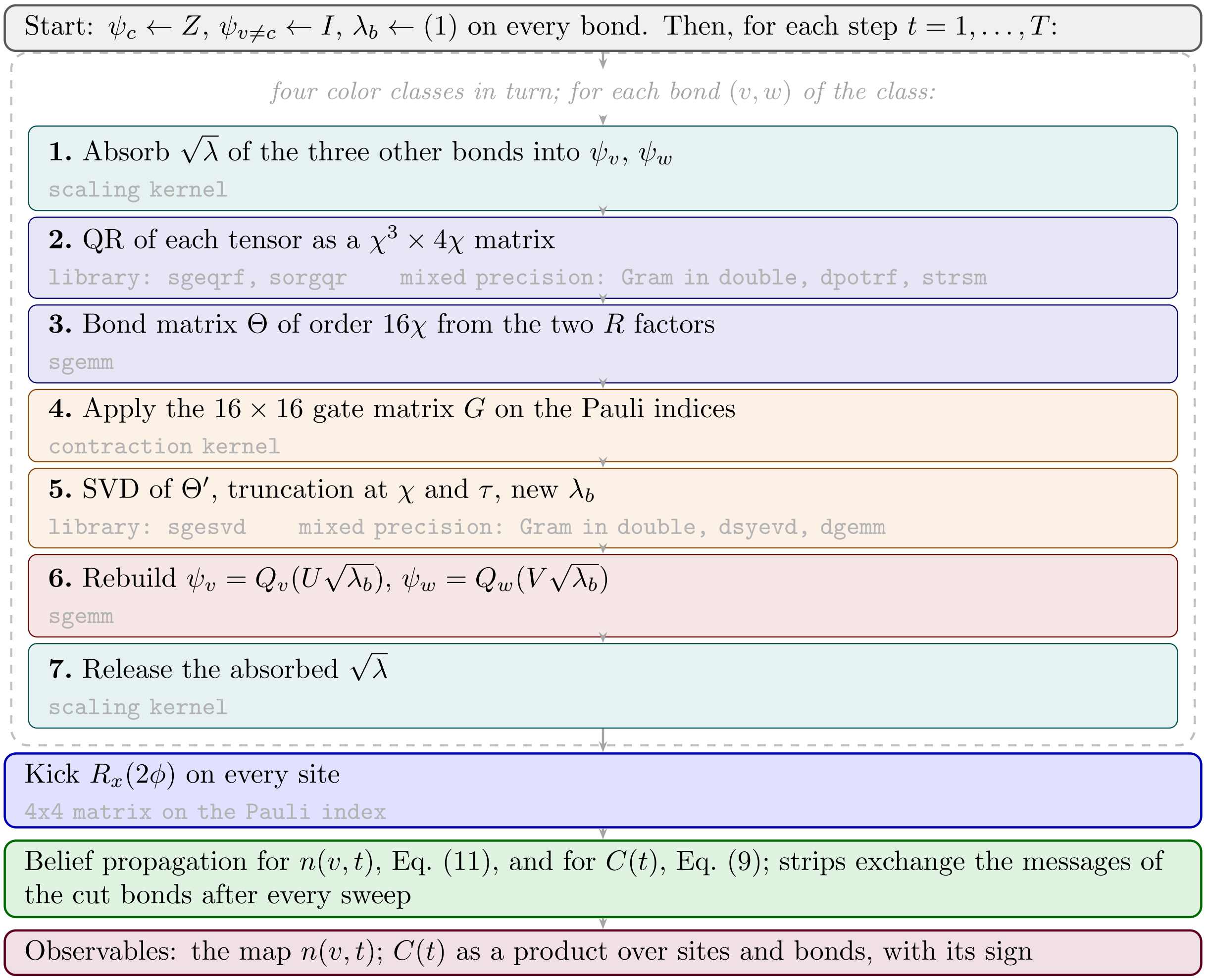
\begin{figure}[H]
\centering
\resizebox{0.97\textwidth}{!}{%
\begin{tikzpicture}[
  font=\small,
  every node/.style={align=left},
  outerbox/.style={draw, rounded corners=4pt, thick, text width=14.6cm,
                   inner xsep=7pt, inner ysep=3pt, fill=#1!12, draw=#1!70!black},
  stepbox/.style={draw, rounded corners=3pt, text width=14.0cm,
                  inner xsep=7pt, inner ysep=3pt, fill=#1!10, draw=#1!60!black},
  arr/.style={-{Stealth[length=4pt,width=3pt]}, thick, gray!70},
  groupfit/.style={draw, rounded corners=6pt, dashed, thick, draw=gray!50, inner sep=6pt},
  looplabel/.style={font=\footnotesize\itshape, text=gray!70},
]
\node[outerbox=gray] (init)
  {Start: $\psi_c\gets Z$, $\psi_{v\ne c}\gets I$, $\lambda_b\gets(1)$ on every bond.
   Then, for each step $t=1,\dots,T$:};
\node[looplabel, below=0.22cm of init] (loop)
  {four color classes in turn; for each bond $(v,w)$ of the class:};
\node[stepbox=teal, below=0.12cm of loop] (s1)
  {\textbf{1.}\ Absorb $\sqrt{\lambda}$ of the three other bonds into $\psi_v$, $\psi_w$
   \sw{scaling kernel}};
\node[stepbox=blue!70!black, below=0.07cm of s1] (s2)
  {\textbf{2.}\ QR of each tensor as a $\chi^3\times4\chi$ matrix
   \sw{library: sgeqrf, sorgqr\qquad mixed precision: Gram in double, dpotrf, strsm}};
\node[stepbox=blue!70!black, below=0.07cm of s2] (s3)
  {\textbf{3.}\ Bond matrix $\Theta$ of order $16\chi$ from the two $R$ factors
   \sw{sgemm}};
\node[stepbox=orange!90!black, below=0.07cm of s3] (s4)
  {\textbf{4.}\ Apply the $16\times16$ gate matrix $G$ on the Pauli indices
   \sw{contraction kernel}};
\node[stepbox=orange!90!black, below=0.07cm of s4] (s5)
  {\textbf{5.}\ SVD of $\Theta'$, truncation at $\chi$ and $\tau$, new $\lambda_b$
   \sw{library: sgesvd\qquad mixed precision: Gram in double, dsyevd, dgemm}};
\node[stepbox=red!70!black, below=0.07cm of s5] (s6)
  {\textbf{6.}\ Rebuild $\psi_v=Q_v(U\sqrt{\lambda_b})$, $\psi_w=Q_w(V\sqrt{\lambda_b})$
   \sw{sgemm}};
\node[stepbox=teal, below=0.07cm of s6] (s7)
  {\textbf{7.}\ Release the absorbed $\sqrt{\lambda}$
   \sw{scaling kernel}};
\node[outerbox=blue, below=0.30cm of s7] (kick)
  {Kick $R_x(2\phi)$ on every site
   \sw{4x4 matrix on the Pauli index}};
\node[outerbox=green!60!black, below=0.14cm of kick] (bp)
  {Belief propagation for $n(v,t)$, Eq.~\eqref{eq:normbp}, and for $C(t)$, Eq.~\eqref{eq:ctbp};
   strips exchange the messages of the cut bonds after every sweep};
\node[outerbox=purple!70!black, below=0.14cm of bp] (meas)
  {Observables: the map $n(v,t)$; $C(t)$ as a product over sites and bonds, with its sign};
\foreach \from/\to in {init/loop, loop/s1, s1/s2, s2/s3, s3/s4, s4/s5, s5/s6, s6/s7,
                       s7/kick, kick/bp, bp/meas}
  \draw[arr] (\from) -- (\to);
\begin{pgfonlayer}{background}
  \node[groupfit, fit=(loop)(s1)(s2)(s3)(s4)(s5)(s6)(s7)] (gatebox) {};
\end{pgfonlayer}
\end{tikzpicture}%
}
\caption{One step of the simulation. The dashed group is the gate of
Section~\ref{sec:gate}, executed once per bond; the gray line of each box names the
routine. Steps 2 and 5 are the two factorizations whose algorithm we change.}
\label{fig:pipeline}
\end{figure}

Steps 1, 3, 4 and 7 are scalings and small contractions. The work is in three places: the
two QR factorizations of $\chi^3\times4\chi$ matrices (step 2), the SVD of a matrix of
order $16\chi$ (step 5), and the two products $Q\,(\cdot)$ of step 6. The products are
matrix multiplications, which a GPU does at its best rate; the two factorizations are
not, and they decide the time of a gate.

\subsection{Algorithm selection: the SVD and the QR}

The whole computation can be run in double precision, state and factorizations alike, and
we do so whenever it fits: that run is our reference and our anchor, at twice the memory.
What is said here about where the time of a gate goes holds for it as well. What follows
is about the state in single precision, which is what lets the largest lattices fit, and
about making it as trustworthy as the reference.

With the library routines in single precision, the standard SVD and a Householder QR, the
SVD of step 5 takes 85\% of the gate at $\chi=40$, so we replace it first. Instead of
factorizing the bond matrix $\Theta'$ directly, we form its Gram matrix
$\Theta'^{\top}\Theta'$ in double precision, take the eigendecomposition
$\Theta'^{\top}\Theta'=V\,S^2\,V^{\!\top}$, and recover $U=\Theta'\,V\,S^{-1}$. Everything
else, the state included, stays in single precision. Going through the Gram matrix squares
the condition number, which is why this route is avoided in single precision; in double
precision the squaring is absorbed. At $\chi=60$ a step goes from 510~s to 201~s on one
card and one stream, and the QR of step 2 becomes 84\% of the gate.

The QR yields to the same idea. For the $\chi^3\times4\chi$ matrix $A$ of step 2 we form
$A^{\!\top}A$ in double precision, factorize it by Cholesky, $A^{\!\top}A=R^{\!\top}R$, and
recover $Q=A\,R^{-1}$. This is the Cholesky QR \cite{fukaya2014choleskyqr2}, whose known
weakness is the same squared condition number: one pass is safe while the condition number
of $A$ stays well below the inverse square root of the precision in which the Gram matrix
is formed, about $10^{8}$ in double precision, and beyond that the standard remedy is a
second pass. We use one pass and check the result by its residual, given below. The step
goes from 201~s to 97~s, about five times faster than
where we started (Figure~\ref{fig:steptime}).

That more precision makes a step faster is counter-intuitive at first. The extra digits
are not spent on the same algorithm: they make a different one admissible. In place of an
SVD and a Householder QR, which proceed column by column, each replacement is a matrix
product to form the Gram matrix, a small symmetric eigenproblem or a Cholesky
factorization of order $16\chi$ or $4\chi$, and another matrix product. Matrix products
are what a GPU does at its best rate, in double precision as well, and the factorization
that remains is of a small matrix.

\begin{figure}[H]
\centering
\includegraphics[width=0.64\linewidth]{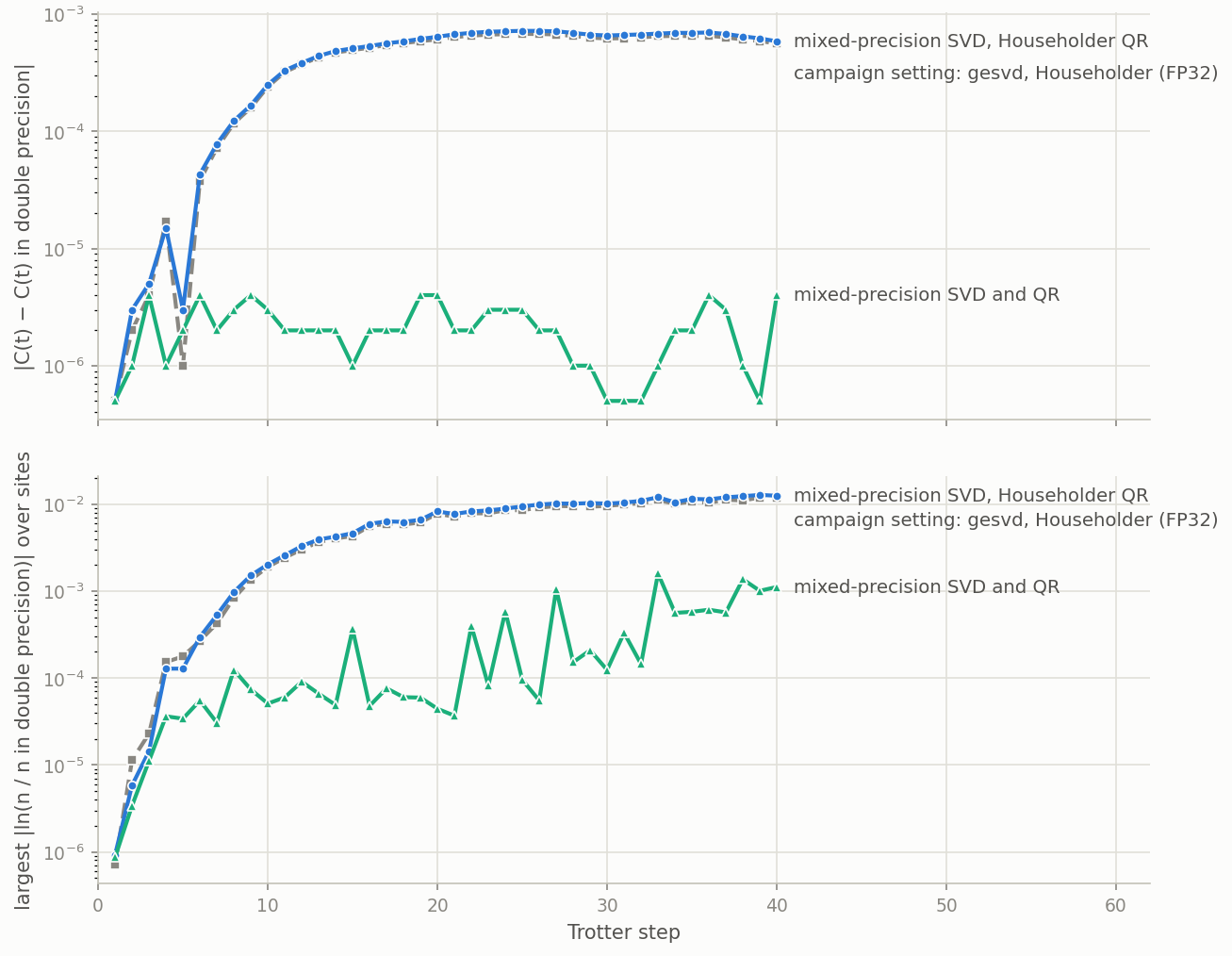}
\caption{Distance from the double-precision run at $\chi=40$, step by step: $C(t)$ (top)
and the largest relative difference of the Pauli weight over the sites (bottom). The
mixed-precision SVD alone leaves the distance unchanged; the mixed-precision QR removes
it. The values of $C(t)$ are printed to $10^{-6}$; exact agreement is drawn at
$5\times10^{-7}$.}
\label{fig:accuracy}
\end{figure}

The second replacement is also the one that improves the result. The Householder QR in
single precision does not reproduce a matrix with $\chi^3$ rows to working precision: its
residual grows with $\chi$, from $9\times10^{-6}$ at $\chi=40$ to $2\times10^{-5}$ at
$\chi=70$, about 100 times that of the Cholesky QR with the Gram matrix in double
($10^{-7}$ at every $\chi$). A gate replaces the site tensors by its $Q$ factors, so this
error enters at every gate and always in the same direction: it is a bias. Against a run
entirely in double precision, the runs with the Householder QR have $|C(t)|$ too large by
1.1\% at step 40 for $\chi=40$ and 2.2\% for $\chi=50$, with either SVD. With both
mixed-precision routines $C(t)$ stays within $4\times10^{-6}$ of the double-precision run
over the 40 steps (Figure~\ref{fig:accuracy}). We have no double-precision run above
$\chi=50$, where it no longer fits on one card.

\subsection{Streams}

Bonds of one class are independent, so their gates can run on concurrent streams of the
same card. With the library routines two streams shorten the step from 510~s to 364~s at
$\chi=60$. With the mixed-precision routines they no longer pay (106~s against 97~s): a
single stream of fast factorizations already keeps the card busy.

\subsection{One node, one to three cards}

The node is a two-socket server with two AMD EPYC\texttrademark{} 7F52 processors of 16
cores each and 512~GB of memory. The three cards are attached by PCIe, each on its own
link of 16~lanes (PCIe~4.0): one to the first socket and two to the second, with no
Infinity Fabric bridge between them. The strips exchange the row at a cut, and the
messages of its bonds, by direct copies from card to card over PCIe. The programs make
no use of this layout: a strip is given a card by its number and nothing else, so the
code is the same on any arrangement of cards. The software is ROCm~7.0 on Ubuntu~24.04.

Table~\ref{tab:scaling} is the same problem on one, two and three cards with the same
options. The one-card run is a single strip, with no cut. The value of $C(t)$ at step 40
agrees to $10^{-6}$ on the three layouts.

\begin{table}[H]
\centering
\begin{tabular}{lrrrrr}
\toprule
Cards & Gates (s) & $C(t)$ BP (s) & Step (s) & Speed-up & Per card \\
\midrule
1 & 27.7 & 5.2 & 32.9 & 1 & 1 \\
2 & 16.0 & 2.9 & 19.0 & 1.73 & 0.87 \\
3 & 11.1 & 2.0 & 13.1 & 2.51 & 0.84 \\
\bottomrule
\end{tabular}
\caption{$21\times11$ lattice, $\chi=40$, mean of steps 26--40, mixed-precision SVD and QR,
one stream per card. ``Per card'' is the speed-up divided by the number of cards. The
three-strip program with all its strips on one card takes 35.9~s: the cuts cost 9\% on
one card.}
\label{tab:scaling}
\end{table}

Which cards are used does not change the time. The two-card run of the table has one
card on each socket; with both cards on the same socket the step takes the same,
18.8 to 19.0~s in six runs over the three pairs of cards. We measured no advantage from
an allocation that is aware of how the cards are attached.

Besides time, more cards buy memory, and how much follows from a count. The state takes
$4\chi^4$ single-precision numbers per site, that is $16\,\chi^4 N$ bytes for a lattice of $N$ sites, and the split
distributes the sites evenly. With $k$ cards of $V$ bytes each,
\begin{equation}
16\,\chi^4\,\frac{N}{k}\;\lesssim\;V
\qquad\Longrightarrow\qquad
\chi_{\max}\;\approx\;\Bigl(\frac{V}{16}\cdot\frac{k}{N}\Bigr)^{1/4}.
\label{eq:memory}
\end{equation}
The largest bond dimension is a function of the number of sites per card, $N/k$, alone,
and it grows only as its inverse fourth root: two cards raise $\chi$ by $2^{1/4}=1.19$ and
three by $3^{1/4}=1.32$, while at fixed $\chi$ they hold two and three times the sites. For
the $21\times21$ lattice ($N=441$) and $V=32$~GB, Eq.~\eqref{eq:memory} gives $\chi_{\max}=47$,
$56$ and $62$ for one, two and three cards. On three cards we measured $60$ (31.2 of
32.0~GB per card; $61$ does not fit): the difference is the workspace of the gate and the
rows at the cuts, which are stored twice. More cards are therefore a way to larger
lattices much more than to larger bond dimensions.

\section{The autocorrelation $C(t)$}
\label{sec:ct}

For the autocorrelation we ask three questions, in order from the one we can answer
completely to the one we cannot: does the result depend on how the lattice is split over
the cards, on the precision of the arithmetic, on the bond dimension?

It does not depend on the split. On the $21\times11$ lattice at $\chi=40$, the runs on
one, two and three cards of Table~\ref{tab:scaling} give the same $C(t)$ at every one of
the 40 steps to $3\times10^{-6}$, with $|C(t)|$ between 0.05 and 0.91 and the values
printed to $10^{-6}$. The same three strips placed on one card or on three give identical
output. The cut is therefore not an approximation: it only decides where the work is
done.

When layouts do disagree, the cause is the precision of the linear algebra. On
$11\times11$ at $\chi=10$, with the library routines in single precision, two and three
strips differ from one strip by 2 to $7\times10^{-4}$ over 40 steps, and by different
amounts for different positions of the cut. With the mixed-precision routines the same
five runs agree to $3\times10^{-6}$, and on $21\times11$ one, two and three strips agree
to $4\times10^{-5}$ or better at $\chi=10$, 20, 30 and 40. The error of the
single-precision factorizations enters at every gate (Section~\ref{sec:perf}), and a
different layout orders the gates differently, so the error shows up as a dependence on
the layout. Changing the routines on a single strip moves $C(t)$ by $2.4\times10^{-3}$,
more than any change of layout. A disagreement between layouts is thus a cheap warning
about the precision of the factorizations, available without any reference run.

How far the precision of the state itself matters we can measure on the $11\times11$
lattice, for which we have runs entirely in double precision at $\chi=40$ and $\chi=50$;
larger bond dimensions do not fit. At $\chi=40$ the mixed-precision run stays within
$4\times10^{-6}$ of the double one for all 40 steps (Section~\ref{sec:perf}). At
$\chi=50$ it stays within $3\times10^{-5}$ for the first 12 steps and then drifts, to
$1.3\times10^{-3}$ at step 40, which is 1.7\% of $C(t)$ at the worst step. So at $\chi=50$
the late $C(t)$ of a single-precision state is good to 1--2\% whatever the routines, and
above $\chi=50$ we have no reference.

\begin{figure}[H]
\centering
\includegraphics[width=1.0\linewidth]{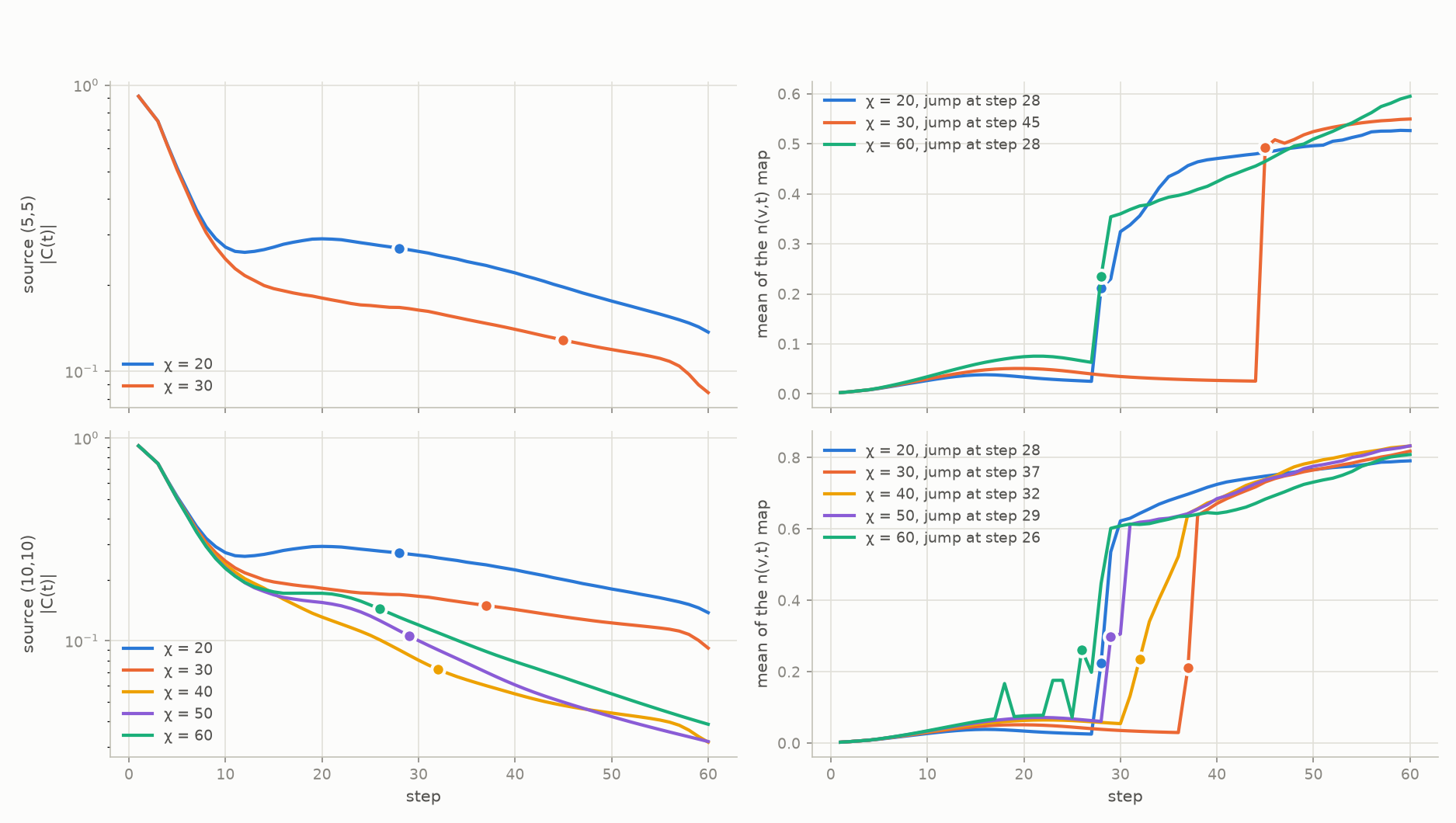}
\caption{$21\times21$ lattice on three cards, one source: $|C(t)|$ (left) and the mean of the
$n(v,t)$ map (right) for each $\chi$; source at $(5,5)$ (top) and at the center $(10,10)$
(bottom). Dots mark the step where the map jumps (Section~\ref{sec:nvt}: the runs of this
figure restart messages). No $C(t)$ was recorded for $\chi=60$
with the source at $(5,5)$.}
\label{fig:ctchi}
\end{figure}

The bond dimension is the question we cannot close. On the $21\times21$ lattice the
autocorrelation depends on $\chi$ so much that it should be written $C_\chi(t)$: each bond
dimension gives its own curve (Figure~\ref{fig:ctchi}, left).

The curves coincide only while no bond has reached $\chi$, and that is very short: the
largest bond dimension is 4 after the first step, 28 after the second, and at the cap
from the third. From then on they separate, in good order at first. At step 8, $C_\chi$
differs from $C_{60}$ by 0.028, 0.014, 0.007 and 0.0015 for $\chi=20$, 30, 40 and 50: the
larger the bond dimension, the closer, as convergence should look. That order holds for
about 12 steps. By step 30 the curves span a factor of three and are no longer
ordered by $\chi$: from the top, $\chi=20$, 30, 60, 50, 40 (Table~\ref{tab:ct21}). In
this range raising $\chi$ does not move the late $C_\chi(t)$ steadily toward a limit.

What breaks the order is a feature every curve has: a stretch where it stops decaying,
where its derivative is zero or nearly so. These stalls fall at steps 13--22 for
$\chi=20$, 25--28 for $\chi=30$ and 17--20 for $\chi=60$, with a slowest decay around
steps 22 and 20 for $\chi=40$ and 50. We read them as the truncated operator interfering
with itself. Their position moves with $\chi$, which is why the curves cross.

The stall of $C_\chi(t)$ also announces the failure of the Pauli-weight estimate, the
subject of Section~\ref{sec:nvt}. There the map $n(v,t)$ jumps: its mean over the sites
changes by more than 0.05 in one step, where it had been changing by less than 0.006. For
the source at the center the jump comes 6 to 10 steps after the stall, at every $\chi$,
and the latest stall ($\chi=30$) has the latest jump (Table~\ref{tab:ct21}). The autocorrelation itself shows no jump, and
Section~\ref{sec:nvt} traces the jump to the estimate of $n(v,t)$ as we ran it in these
runs: with the messages of its belief propagation kept from step to step the
map does not jump.
That it follows the stall at every $\chi$ is an observation we record without an
explanation.

\begin{table}[H]
\centering
\begin{tabular}{lrrrrr}
\toprule
 & $\chi=20$ & $\chi=30$ & $\chi=40$ & $\chi=50$ & $\chi=60$ \\
\midrule
$|C_\chi|$ at step 30 & 0.264 & 0.166 & 0.080 & 0.100 & 0.120 \\
$|C_\chi|$ at step 60 & 0.138 & 0.092 & 0.0316 & 0.0318 & 0.0387 \\
Stall of $|C_\chi(t)|$ (steps) & 13--22 & 25--28 & 22$^\ast$ & 20$^\ast$ & 17--20 \\
Step where the $n(v,t)$ map jumps & 28 & 37 & 31--32 & 29 & 26 \\
\bottomrule
\end{tabular}
\caption{$21\times21$ lattice, three cards, one source at the center. The stall is the
range of steps where $|C_\chi(t)|/|C_\chi(t-1)|\ge0.995$; an asterisk marks the step of
slowest decay when the ratio stays below that (0.96 at $\chi=40$, 0.99 at $\chi=50$).}
\label{tab:ct21}
\end{table}

\section{The Pauli weight: the $\chi$ BP and the $\chi\times\chi$ BP}
\label{sec:nvt}

The Pauli weight can be estimated from the same tensors by the two belief propagations of
Section~\ref{sec:sim}. The $\chi$ BP, Eq.~\eqref{eq:normbp}, works on the diagonal
approximation
and its message is a vector of $\chi$ numbers; it is the cheaper one and the one our
programs have used so far. The $\chi\times\chi$ BP, Eq.~\eqref{eq:fullbp}, works on the
double layer and its message is a matrix. On the $11\times11$ lattice and 40 steps the
$\chi$ BP gives no sign of trouble: the maps on one and two cards agree to about
$10^{-4}$ early and $10^{-2}$ late, and the bound $n(c,t)\ge C(t)^2$ holds. On the
$21\times21$ lattice, followed for longer, it failed after a few tens of steps,
abruptly. This section shows the failure and its two causes: the diagonal approximation, whose exact
value goes wrong on a lattice with loops, and our restart of the messages of a bond when
its dimension changes,
which moved the BP onto that value. With the messages kept, neither BP converges to that
non-physical solution.
The section then measures what still separates the two, the price of the
$\chi\times\chi$ BP, and ends on the $11\times11$ lattice, where the two differ without
any jump to announce it. The scan of Section~\ref{sec:seismic} uses 3~steps and is not affected.

\subsection{The jump of the $\chi$ BP}

\begin{figure}[H]
\centering
\includegraphics[width=\linewidth]{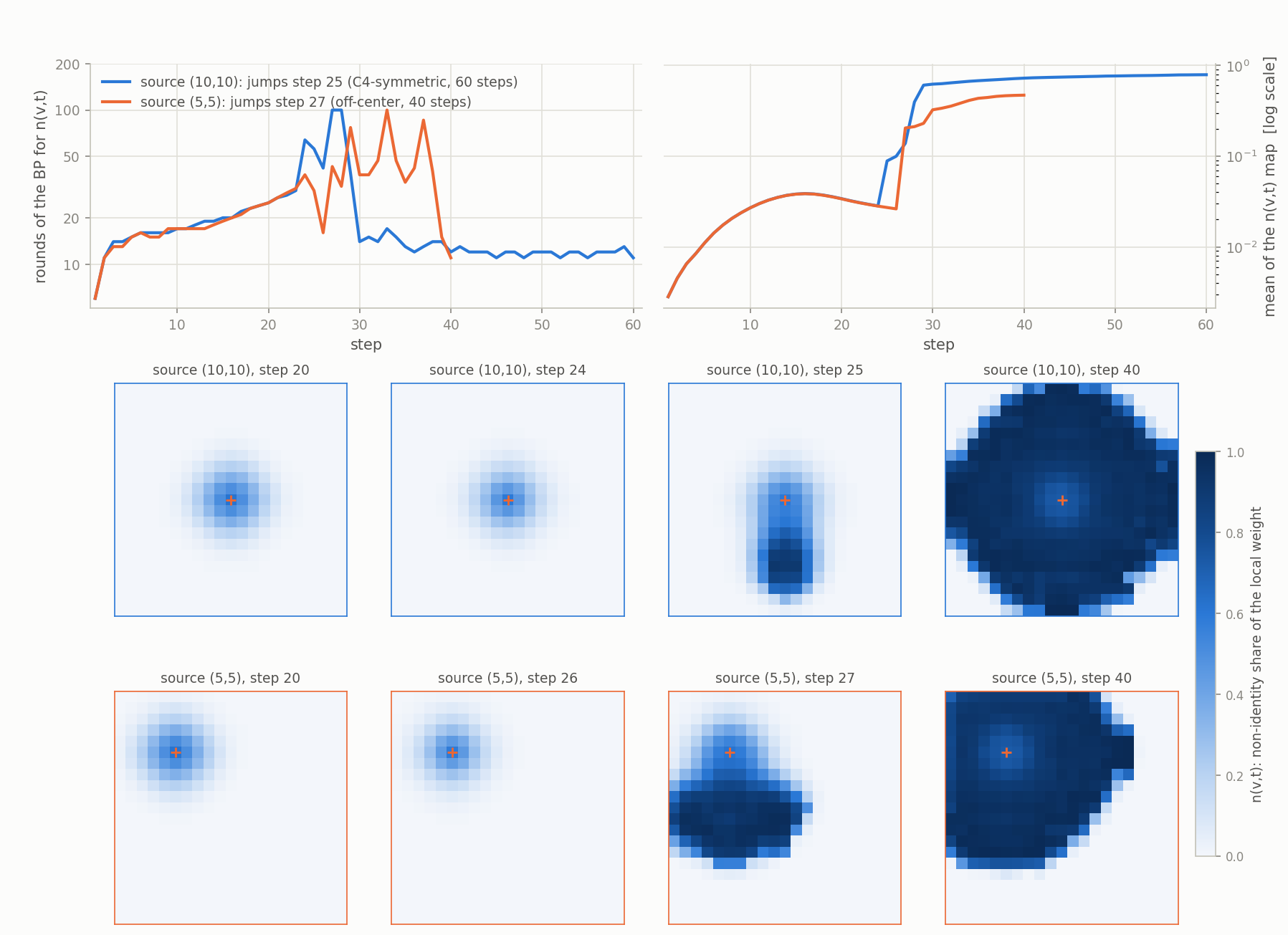}
\caption{$21\times21$ lattice on one card, $\chi=20$, for two positions of the source.
Top: rounds of the BP for $n(v,t)$ at every step, and the mean of the map (log scale).
Below: the map well before the jump, one step before, at the jump, and at step 40; the
cross marks the source.}
\label{fig:jump}
\end{figure}

The Pauli weight $n(v,t)$ is a probability: the probability that a Pauli string of
$O(t)$, drawn with weight $c_P^2$, acts on site $v$. Its mean over the sites,
\begin{equation}
\bar n(t)=\frac1N\sum_v n(v,t),
\end{equation}
is the fraction of the lattice that the operator occupies. A gate moves weight only
between neighboring sites, and what we observe is a mean that changes smoothly: in all
our runs on $21\times21$ it changes by at most 0.0053 from one step to the next, until a
step at which it changes by 0.06 to 0.47. We call that step the \emph{jump}, and we
detect it as the first step with $|\bar n(t)-\bar n(t-1)|>0.05$, ten times the largest
change seen before it in any run.\footnote{A change of the mean is a change of the
distribution. The Kolmogorov--Smirnov distance between the maps of two consecutive steps
marks the same steps: from step 12 on it decreases from 0.07 to 0.02, and at the jump it
is 0.13 to 0.57. It is of no use in the first 10~steps, while the wave is still reaching
new sites.} At the jump the diamond that the wave has drawn so far is lost in a single
step, and the weight then spreads over the rest of the light cone
(Figure~\ref{fig:jump}). On $21\times21$ it happens after 25 to 45 steps, depending on
the bond dimension and without order in it (Table~\ref{tab:ct21}).

The jump survives a change of precision and a change of layout. A run entirely in double
precision
jumps at the same step, with the same maps; one card with no cut and three cards jump
alike; and sources at the center, next to an edge and next to a corner jump within
5~steps of each other. Before and after it the weight outside the light cone of the
source is zero, so the filled map is wrong and still causal.

A run can recognize the jump from its own output, with no reference. In each of the 13
runs we made on $21\times21$ the mean $\bar n(t)$ jumps while $|C(t)|$, computed from the
same state, changes by the same factor as in the step before (for example 0.989 and
0.989 at $\chi=20$, 0.985 and 0.985 at $\chi=30$). A map that jumps under a smooth $C(t)$
is the signature of an estimate that has changed solution while the state has not
changed character.

The test case was built with the belief propagation in mind. In our earlier work the
autocorrelation had collapsed on two-dimensional lattices at certain bond dimensions, a
failure of its BP to converge to the right solution, and we found that a problem with the
four-fold symmetry of the square, the source at the center of a lattice with an odd
side, did not have it. We kept that choice here, to take one convergence problem out of
the way before looking at another. It also gives a second check, since the map must have
the same symmetry about the source. Every smooth map we show has it, to 0.02 at a site, the mark left by the
order in which the gates are applied. At the jump the symmetry is lost in one step: at
step 25 a site and its mirror image differ by 0.9 (Figure~\ref{fig:jump}). A map that
breaks a symmetry the dynamics keeps is not physical, whatever else is known about it.

\subsection{The two causes: the diagonal approximation and a restart}
\label{sec:cause}

Equation~\eqref{eq:normbp} contains two approximations, the belief propagation and the
square. To separate them we need the
true value, and on a strip of a few rows we can have it: the double layer is contracted
exactly, column by column, from the site tensors that a run saves at every step. The
same can be done for the diagonal approximation. On the ladder this gives four numbers for the
same tensors: the exact contraction of the double layer, which is the true $n(v,t)$ of
the stored state; the exact contraction of the diagonal approximation; and the BP estimate of
each.

\begin{figure}[H]
\centering
\includegraphics[width=\linewidth]{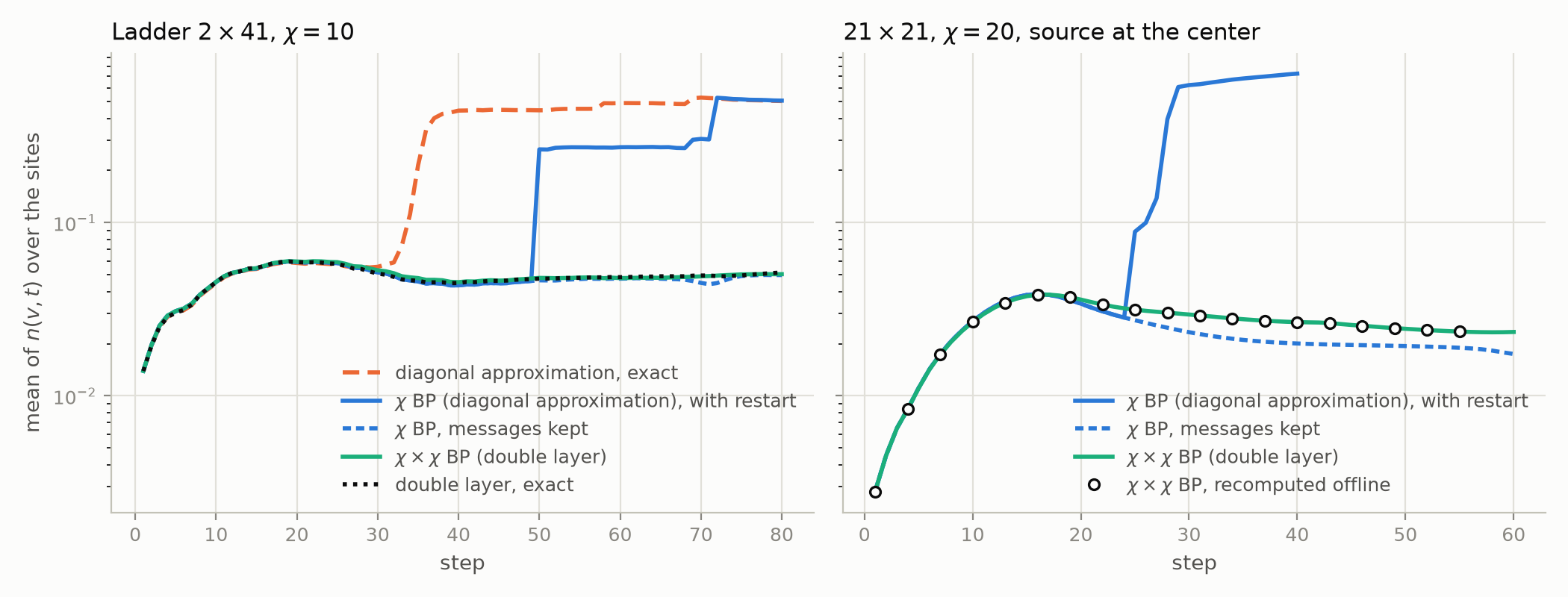}
\caption{Mean of the map against the step. Left: ladder $2\times41$, $\chi=10$, where both
networks are contracted exactly. Right: $21\times21$, $\chi=20$, source at the center,
where no exact contraction is available; the circles are the $\chi\times\chi$ BP
recomputed offline from the saved tensors, in double precision. The solid blue line is
the $\chi$ BP as we first ran it, with the restart of messages; the dashed blue line
is the same BP with the messages kept.}
\label{fig:exact}
\end{figure}

Figure~\ref{fig:exact}, left, shows them on the ladder at $\chi=10$, and three things can
be read from it. The first is that the true mean does not jump: it changes smoothly over
the 80~steps. The second is that the diagonal approximation fails by itself, with no BP
involved: from step 33 its exact contraction leaves the true value and goes to a filled
map, and the sum of its weights grows without bound where that of the double layer stays
of order 1. The third is what the jump is. The $\chi$ BP stays near the true value for
another 16~steps, because it starts every step from the messages of the previous one,
and at step 50 it moves onto the value of the diagonal approximation, for a reason given below.
The jump is therefore the BP reaching the correct answer of the wrong network; in the
steps between, the estimate is better than the network it is computed on. At $\chi=20$
the order of events is the same, only earlier. On strips of three and five rows the true
mean does not jump either, and the $\chi$ BP does (Table~\ref{tab:conv}). Here and in what follows, true means
exact for the stored tensors, which are themselves truncated: it is the weight of the
state the simulation holds, not of the dynamics. The difference can be seen on a strip
of seven rows at $\chi=3$, the widest we contracted. There the exact mean agrees with
both BPs to 0.0003 for 50~steps and then, from step 55, goes from 0.010 to more than
0.2, with an exact total weight of $10^{4}$, while both BPs stay where they were. At so
small a bond dimension the stored state itself breaks down, and no estimate made on its
tensors sees it.

The diagonal approximation explains where the BP goes. What sends it there is a choice
we made. As the operator evolves, a gate changes the dimension of its bond, and when it
did, we restarted the two messages of that bond from a uniform one, a cold start for
that bond, where we should have extended the messages of the step before to the new
dimension. A BP on a
lattice with loops can have more than one solution, and the $\chi$ BP has two here: one
near the true value, which it follows by continuity from the first step, and the exact
value of the diagonal approximation. The restart is what moves it from the first to the
second: at the step of the jump the bonds that changed dimension were 7 of 121 on the
ladder and 42 of 840 on $21\times21$. Bonds change dimension at most steps, so the
restart is always there; it takes effect once the second solution is there to receive
the BP. When the messages are extended across the change, with zeros in the
new entries, the $\chi$ BP does not jump (Figure~\ref{fig:exact}, dashed lines). On the
strips it then stays as close to the exact value as the $\chi\times\chi$ BP for the
80~steps. On $21\times21$ it is smooth for the 60~steps, at $\chi=20$, 30 and 40, but
there it no longer agrees with the $\chi\times\chi$ BP: the two separate, by an
amount measured in Section~\ref{sec:repair}. The precision of the
computation was never the cause, because a run in double precision restarts the same
messages and jumps at the same step.

The autocorrelation has no second solution of that kind to fall onto: its BP,
Eq.~\eqref{eq:ctbp}, works on the network of the operator itself, with no surrogate, and
the symmetric test case was chosen because there this BP had shown no other. The
square is exact only in a
canonical gauge, which the bond vectors provide on a lattice without loops: on a chain
the $\chi$ BP never jumps, in 80~steps at bond dimensions from 2 to 20. On a lattice with
loops the gauge is canonical only approximately, and how long the diagonal approximation survives depends
on the lattice and on the gate; the notes in the repository record those tests.

\subsection{The $\chi\times\chi$ BP}
\label{sec:repair}

The $\chi\times\chi$ BP drops the diagonal approximation and keeps the BP. Its message is the table of
overlaps between the $\chi$ directions of a bond as seen through the rest of the
lattice, and the $\chi$ BP is the same update with that table forced to be diagonal. On
the strips it follows the exact value for the 80~steps, with no jump (the green line of
Figure~\ref{fig:exact}), as the $\chi$ BP with kept messages does. There the converged
table is almost diagonal, so the two have to agree. Both are still
BPs on a lattice with loops and neither is exact: on the strip of three rows at
$\chi=10$ the true mean rises from 0.04 to 0.07 around step 50 and comes back, and
neither follows it.

\begin{figure}[H]
\centering
\includegraphics[width=0.9\linewidth]{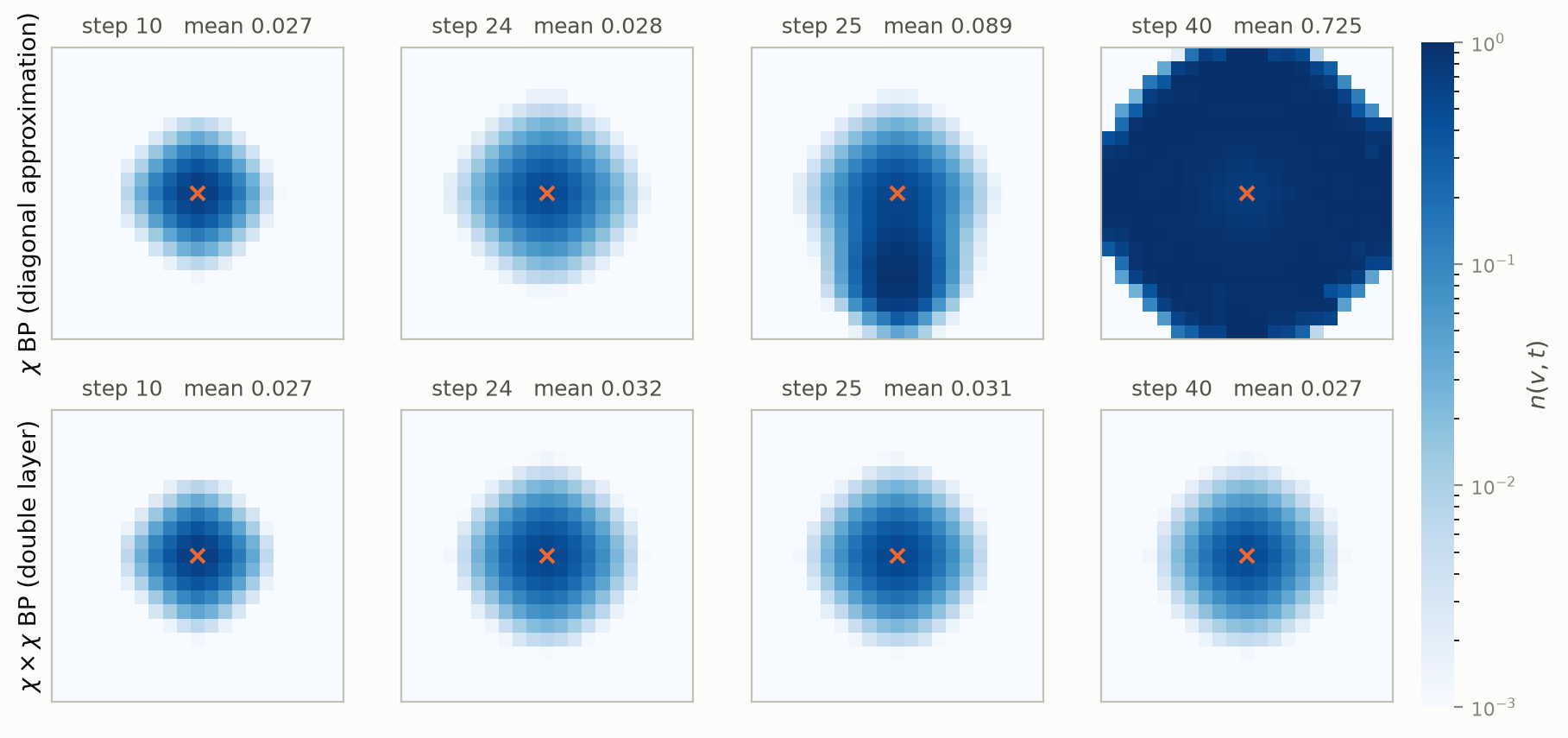}
\caption{$21\times21$, $\chi=20$, source at the center (cross): the map $n(v,t)$ from the
same tensors by the $\chi$ BP as we first ran it, with the restart of messages (top),
and by the $\chi\times\chi$ BP (bottom). The first jumps at step 25.}
\label{fig:maps}
\end{figure}

On the $21\times21$ lattice there is no exact value to compare with, and what we can say
is of a different kind. The $\chi\times\chi$ BP does not jump in 60~steps
(Table~\ref{tab:conv}): at $\chi=20$ the mean $\bar n(t)$ never changes by more than
0.0032 in one step, and the map stays the diamond that the wave has drawn
(Figure~\ref{fig:exact}, right, and Figure~\ref{fig:maps}). The wave has stalled, as on
the strips, and its mean decreases slowly, from 0.036 at step 20 to 0.023 at step 60. An
independent implementation, written in a different language and run in double precision
on the saved tensors, agrees with the program to $5\times10^{-5}$ in the mean and
$10^{-3}$ at every site. Cut into three strips on three cards, the estimate equals that
of one strip to $6\times10^{-4}$ at every site.

The two BPs, both with their messages kept, do not give the same map on this lattice.
They agree at every site for the first 10~steps and then separate smoothly: by step 40
the mean of the $\chi$ BP is about a quarter below that of the $\chi\times\chi$ BP, at
$\chi=20$, 30 and 40 alike, and it stays so to step 60. The off-diagonal part
that one full update produces from the diagonal messages measures the distance between
the two: its largest value over the bonds is 0.02 to 0.06 of a message on the strips,
and on $21\times21$ it grows from 0.02 at step 5 to 0.13 at step 20 and 0.17 at step 30.
Where we have an exact value, on the strips, both BPs are close to it, and equally so.
On $21\times21$ we have none, and which of the two maps is the closer one is open. The
$\chi\times\chi$ BP is defined on the true network, and its equations, unlike those of
the $\chi$ BP, do not depend on the basis chosen for the bonds; the solution a run
reaches depends, for both, on the messages it starts from.

\begin{table}[H]
\centering
\small
\begin{tabular}{llccccc}
\toprule
 & & & \multicolumn{2}{c}{$\chi$ BP: jump} & \multicolumn{2}{c}{$\chi\times\chi$ BP, messages kept} \\
Lattice & $\chi$ & Exact $\bar n(t)$ & restart & kept & jump & slow steps (most rounds) \\
\midrule
Strip $2\times41$ & 10 & smooth & step 50 & none & none in 80 steps & 51--56 (200) \\
Strip $3\times41$ & 10 & smooth & step 34 & none & none in 80 steps & 31 (177) \\
Strip $5\times41$ & 4  & smooth & step 53 & none & none in 80 steps & 34--36 (200) \\
$21\times21$, one card & 20 & not available & step 25 & none & none in 60 steps & 41--47 (200) \\
$21\times21$, three cards & 20 & not available & step 28 & none & none in 60 steps & 42--46 (200) \\
$21\times21$, three cards & 30 & not available & step 37 & none & none in 60 steps & 34--40 (187) \\
$21\times21$, three cards & 40 & not available & step 31 & none & none in 60 steps & 39--45 (200) \\
\bottomrule
\end{tabular}
\caption{The two belief propagations on the same tensors, one source in the middle. The
$\chi$ BP is given twice: with the restart of the messages of a bond that changes
dimension, as we first ran it, and with those messages kept (80~steps on the strips,
60 on $21\times21$; the runs with kept messages on $21\times21$ are on one card). A
step of the $\chi\times\chi$ BP starts from the messages of the step before and makes
up to 20~rounds, then up to 200 more until no message changes by more than $10^{-5}$,
and up to 100 before the map is read: 320 at most. A slow step is one that needs 30 or
more of the 200 further rounds, whose number is in parentheses; the other steps need
1 on one card and about 15 on three. The last row is from a run with the
$\chi\times\chi$ BP on three concurrent streams.}
\label{tab:conv}
\end{table}

The $\chi\times\chi$ BP has the same convergence issues as the $\chi$ BP, and
Table~\ref{tab:conv} is their summary. They come in three parts. The first is that this
BP has multiple solutions. Started from uniform messages at every step, it gives the same
map as above until step 36, and from step 37 a different one, with a mean of 0.10 to
0.17; on the strip of three rows this happens from step 34. The solution that follows
the true value on the strips is the one reached by continuity, starting every step from
the messages of the step before. The second is how little it takes to lose it, as for
the $\chi$ BP: our first version restarted the messages of a bond that changed
dimension, and on $21\times21$ that estimate jumped at step 48, when 29 of the 840
bonds had changed. It held 23~steps longer than the $\chi$ BP under the same restart,
and with the messages kept it does not jump. The third is that the convergence is not
uniform in time. In every run there is a short stretch of slow steps, where the
number of rounds grows by an order of magnitude and then returns to normal. A large
number of rounds is the sign of a difficult convergence, or of more than one solution
nearby, and it is a cost that shows at run time: on one card these few steps take about
40\% of the 60-step run.

The $\chi\times\chi$ BP also gives an estimate of the sum of all the weights,
$Z=\sum_P c_P^2$, as the product of the site normalizations divided by that of the
bonds, and it tells the solutions apart. On the solution reached by continuity $\ln Z$
stays between 0 and 0.43 for the 60~steps, close to the exact sum on the strips, which
is of order 1. On the solutions reached from uniform messages it is between $-2$ and
$-7$, and after the jump of our first version it was 9 and growing. A solution whose
$\ln Z$ moves far from that of the step before can be rejected without a reference. The
check sees a wrong solution of the BP; it does not see a damaged state: on the strip of
seven rows the exact total weight reaches $10^{4}$ while the BP still reports about 1.

\begin{figure}[H]
\centering
\includegraphics[width=\linewidth]{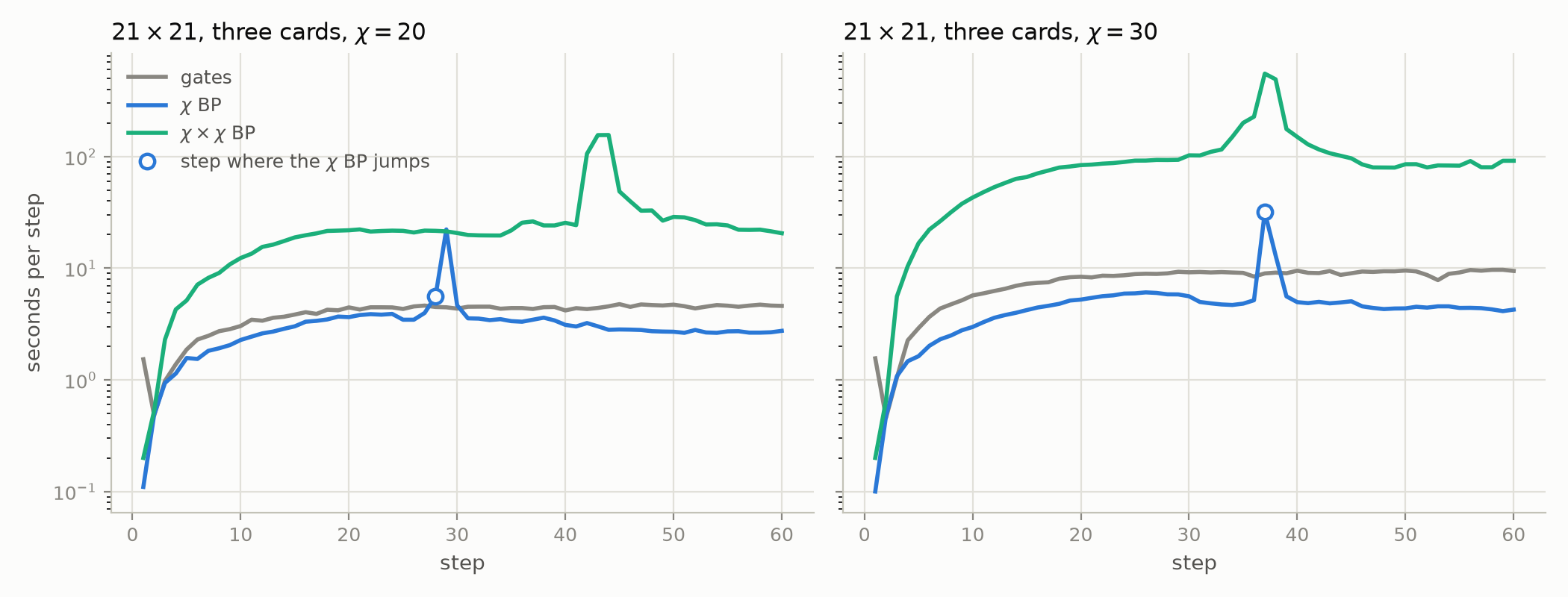}
\caption{$21\times21$ lattice on three cards, source at the center: time of the gates
and of the two belief propagations for $n(v,t)$ at every step, for $\chi=20$ and
$\chi=30$. The circle marks the step where the $\chi$ BP jumps.}
\label{fig:bptime}
\end{figure}

The price is in the BP. A message has $\chi^2$ numbers in place of $\chi$, which is
negligible next to the site tensors, and one update costs of the order of $\chi^5$
operations in place of $\chi^4$. Figure~\ref{fig:bptime} shows what this does to a
step, on the same lattice and source at two bond dimensions. The time of the gates levels off after the first steps. The $\chi$ BP
costs less than the gates at every step. The $\chi\times\chi$ BP costs more than the
gates from the first few steps on, about four times more at $\chi=20$ and ten times
at $\chi=30$, and its slow steps stand out as a peak. The two BPs need about the same
number of rounds; a round of the $\chi\times\chi$ BP costs more.

The two BPs are best seen as one estimate with an optimization: the $\chi$ BP is the
$\chi\times\chi$ BP with diagonal messages. For the first 10~steps the two agree at
every site, so a run of a few steps should use the $\chi$ BP. A longer run can change to
the $\chi\times\chi$ BP on the fly, starting it from the messages of the $\chi$ BP:
switched at step 20, it gives the same map as the $\chi\times\chi$ BP used from the
first step. More cards help the BP less than they help the gates.

\subsection{Without a jump: the $11\times11$ lattice}
\label{sec:small}

\begin{figure}[H]
\centering
\includegraphics[width=\linewidth]{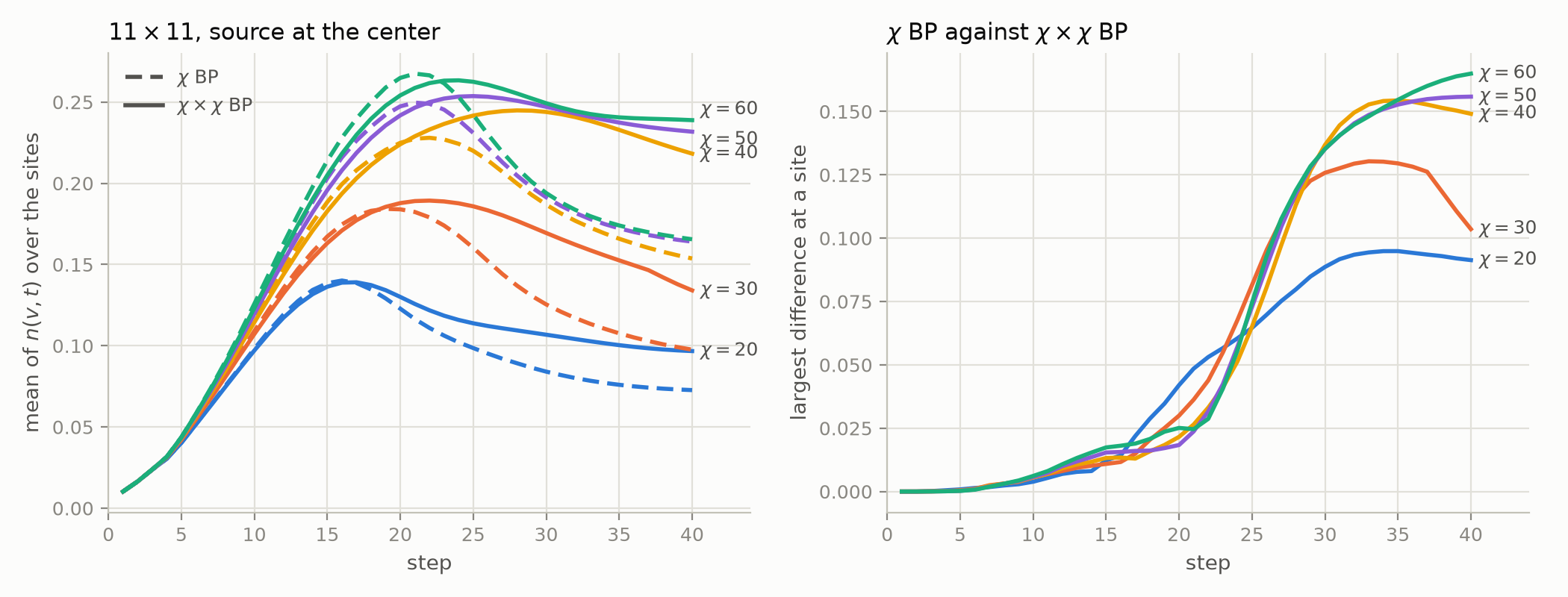}
\caption{$11\times11$ lattice on one card, source at the center, for $\chi$ from 20 to 60,
the largest that one card holds.
Left: mean of the map by the $\chi$ BP (dashed) and by the $\chi\times\chi$ BP (solid).
Right: largest difference between the two maps at a site.}
\label{fig:small}
\end{figure}

Figure~\ref{fig:small} shows the Pauli weight on the $11\times11$ lattice as computed
by the $\chi$ BP and by the $\chi\times\chi$ BP, for bond dimensions from 20 to 60.
Neither jumps in 40~steps. For the first 10~steps the two maps agree at every site. From
about step 15 they separate: the mean of the $\chi$ BP turns down while that of the
$\chi\times\chi$ BP keeps rising or falls more slowly, and by step 40 the first is
lower than the second by a quarter to a third.

For each bond dimension and each BP the Pauli weight has its own distribution over the
sites and its own amplitude. The dependence on the bond dimension is the one already seen in
the autocorrelation, where each $\chi$ gives its own curve $C_\chi(t)$
(Section~\ref{sec:ct}, Figure~\ref{fig:ctchi}): the map is another view of the same
feature. The two differ in one respect. The mean of the map is ordered in $\chi$ at every
step, a larger bond dimension giving a larger mean, where the curves $C_\chi(t)$ cross
after the first 10~steps. We believe the reason is that the mean adds weights that are
all positive, so that keeping more of the operator can only add to it, while $C(t)$ is a
single signed coefficient. For the first 5 to 10~steps there is no difference between
the two BPs; after that they differ, without any jump, on this lattice as on
$21\times21$, and we have no exact value here to say which is right. Our earlier runs on
this lattice did not show it: the cards agreed with each other and the mean was smooth,
and neither can reveal an approximation that all the runs share. The scan of
Section~\ref{sec:seismic} stops at step 3, where the two BPs agree.
Appendix~\ref{sec:appcost} gives their cost on this lattice.

In summary, the jump came from our restart of messages and is gone when they are
extended. The $\chi$ BP rests on the diagonal approximation, which is exact without
loops; the $\chi\times\chi$ BP does not, at a higher cost. The two agree for the first
5 to 10~steps and wherever we have an exact value; beyond that they differ on
two-dimensional lattices, and which is closer is open. Both are belief propagations:
they converge to a solution that depends on where they start, and neither accounts for
the loops. The tools of this section, exact contractions on strips, the estimated total
weight, and the rule never to restart a message, are there to tell when the estimate can
be trusted.

\section{An application: finding a faulty coupling on 1024 qubits}
\label{sec:seismic}

The last section puts the code to work. The task is to find, on a $32\times32$ lattice,
the one bond whose gate differs from the others, using nothing but the Pauli weight. This
is the detection method of \cite{dalberto2026tomography}, in the spirit of
\cite{Mi2021Information}, and we call a run of it a \emph{scan}. Sources are placed on two
shifted grids of period 6, with 36 and 25 sources, and each grid is simulated twice: with
the nominal gates, and with the gate of one bond replaced by
$U'_b=\exp[\,i\,\tfrac{J'\epsilon}{2}(XX+YY)]$ with $J'=0.8$, which has a smaller
$XX+YY$ angle and no $ZZ$ rotation. The bond is then named from the ratio of the two
Pauli-weight fields, with no knowledge of where or what the modification is. The four
runs together are a \emph{trial}. They use $\chi=30$, 3~steps and the light-cone
allocation with $v_{\rm hop}=0.9$.

The scan finds the bond. On our test bond the modified gate is at rank 1 on two and on
three cards, with the same score in three repeats and a score flat to 0.3\% for $\chi$
between 20 and 40. What the paper adds to \cite{dalberto2026tomography} is how fast this
can be done, how often it succeeds, and what exactly the scan responds to.

It is fast because everything of Section~\ref{sec:perf} applies
(Table~\ref{tab:seismic}). A run takes 14~s on three cards and a trial about 1~minute.

\begin{table}[H]
\centering
\begin{tabular}{lrrr}
\toprule
Layout and options & Step 3 gates (s) & One run (s) & Trial (s) \\
\midrule
3 cards, no light cone & 40.4 & 54.8 & 215 \\
2 cards, light cone & 39.7 & 50.4 & 200 \\
3 cards, light cone & 28.9 & 36.9 & 149 \\
2 cards, light cone, mixed precision & 8.6 & 18.8 & 75 \\
3 cards, light cone, mixed precision & 6.2 & 14.0 & 61 \\
\bottomrule
\end{tabular}
\caption{$32\times32$, one modified bond, $\chi=30$, 3~steps. Scores are identical with
and without the mixed-precision routines.}
\label{tab:seismic}
\end{table}

\begin{figure}[H]
\centering
\includegraphics[width=0.92\linewidth]{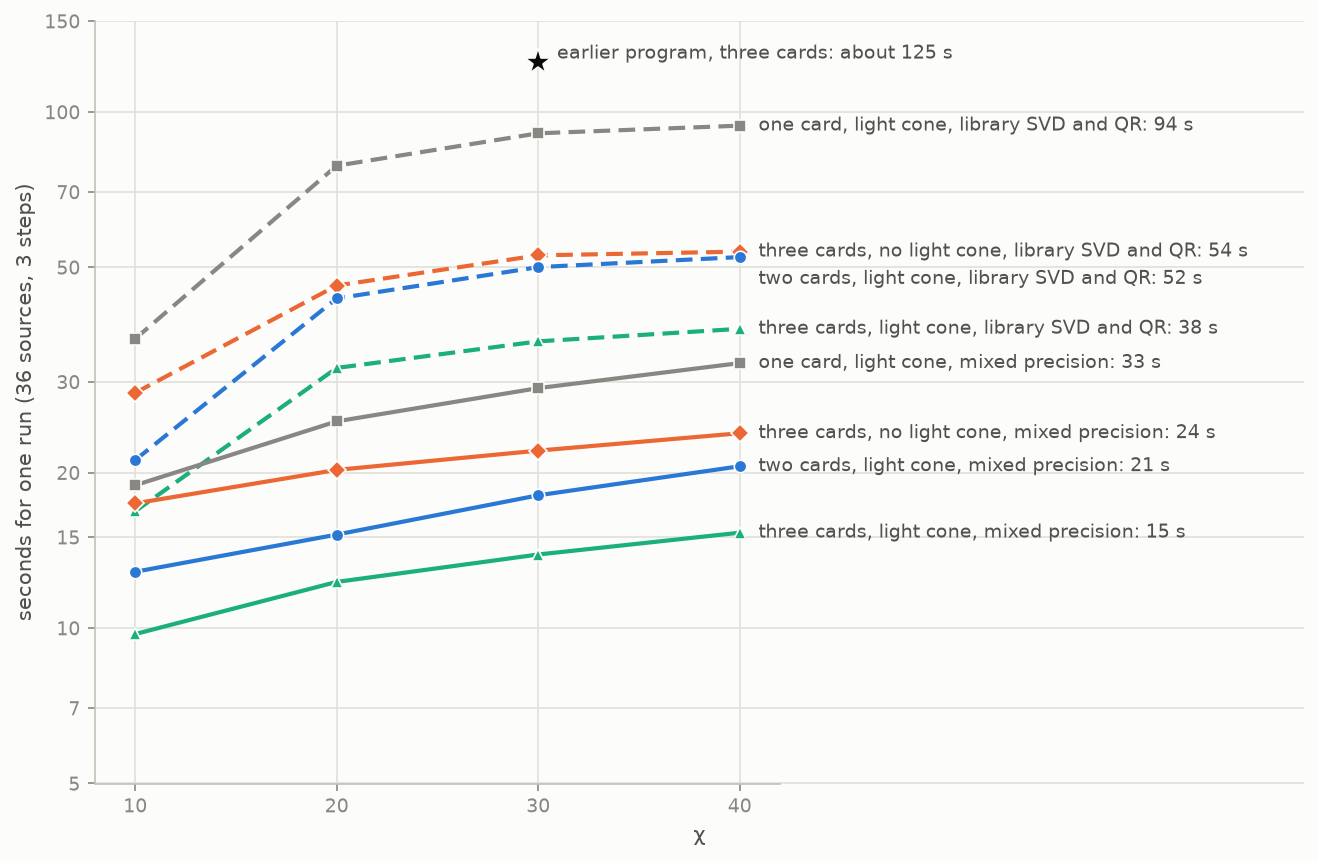}
\caption{Time of one run of the scan on the $32\times32$ lattice (36 sources, 3~steps)
against the bond dimension. Dashed lines: library SVD and QR in single precision. Solid
lines: mixed-precision SVD and QR. Colors and markers give the layout: one card
(squares), two (circles), three (triangles), and three cards without the light-cone
allocation (diamonds). The star is the earlier hand-written program on three cards, from
our notes.}
\label{fig:seistime}
\end{figure}

Figure~\ref{fig:seistime} shows the same progression at four bond dimensions and with a
one-card run added. Every step of the way lowers the curve: the light cone, each further
card, and above all the mixed-precision routines. With them the time hardly depends on
$\chi$, because in 3~steps few bonds grow past 30. On one card the run takes 29~s at
$\chi=30$, so the three cards are worth a factor of 2.1 here.

\begin{figure}[H]
\centering
\includegraphics[width=\linewidth]{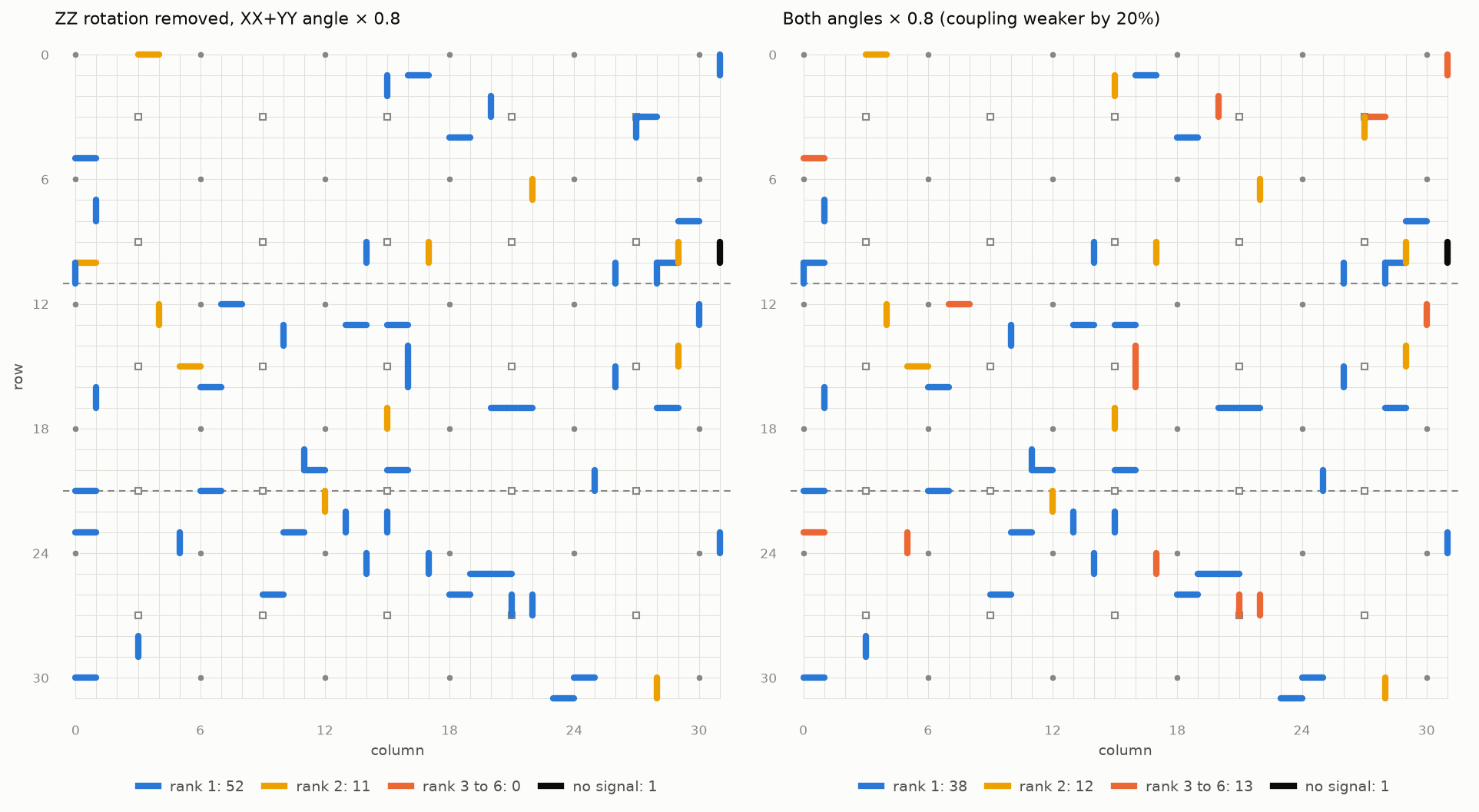}
\caption{The 64 surveyed bonds on the $32\times32$ lattice, colored by the rank the scan
gives to the true bond, for the modified gate of this section (left) and for a coupling
weaker by 20\% (right, Section~\ref{sec:gates}). Dots and squares are the sources of the two
scans; dashed lines are the cuts between the three cards.}
\label{fig:survey}
\end{figure}

It succeeds often, and when it does not we can say why. Over 64 random bonds, which take
33 minutes, the modified bond is at rank 1 for 52 (81\%) and within the first two for 63
(98\%); in the 11 cases of rank 2 it loses to a neighboring bond. One bond gives no
signal at all, and Figure~\ref{fig:survey} shows why: it is on the last column, 3~hops
from the nearest source, and in 3~steps the wave does not get there. This is a matter
of coverage and not of the method. The sources sit on a grid of period 6 and the lattice
is 32 sites wide, so the last row and the last column are left over: 30 of the 1984 bonds
(1.5\%) have both ends three or more hops from every source, and a survey of 64 bonds is
expected to contain one. One more row and column of sources, or one or two more steps,
would cover them.

\subsection{What the scan responds to}
\label{sec:gates}

The modified gate differs from the nominal one in two ways, a smaller $XX+YY$ angle and
no $ZZ$ rotation, and a faulty coupling on a device could be either or both. To separate
them we put six gates on the same bond, $(6,14)$--$(6,15)$, 2~hops from the nearest
source, and repeat the scan (Table~\ref{tab:gates}). The local signal is
$L=-\ln(n_{\rm mod}/n_{\rm nom})$ at the far end of the bond.

\begin{table}[H]
\centering
\small\setlength{\tabcolsep}{4pt}
\begin{tabular}{lcccll}
\toprule
Gate on the bond & $XX{+}YY$ & $ZZ$ & Score & Found & $L$, steps 2 / 3 \\
\midrule
Nominal (check)            & 0.10 & 1.0 & 0     & no signal & 0 / 0 \\
$ZZ$ removed, $XX{+}YY\times0.8$ & 0.08 & 0 & 5.767 & rank 1 & 1.07 / 0.81 \\
$ZZ$ removed only          & 0.10 & 0   & 5.232 & rank 1 & 0.96 / 0.75 \\
Both angles $\times\,0.8$  & 0.08 & 0.8 & 1.114 & rank 1 & 0.23 / 0.10 \\
$ZZ\times0.8$ only         & 0.10 & 0.8 & 0.866 & rank 1 & 0.18 / 0.08 \\
$XX{+}YY\times0.8$ only    & 0.08 & 1.0 & $<0.14$ & not found & 0.04 / 0.02 \\
\bottomrule
\end{tabular}
\caption{One bond of the $32\times32$ lattice with six different gates (the two angles are in radians; the second row is the gate of Section~\ref{sec:seismic}), three cards,
$\chi=30$, 3~steps.}
\label{tab:gates}
\end{table}

Nine tenths of the signal of the scan above is the missing $ZZ$ rotation: with it, the
weight that reaches the far end of the bond falls to 34\% of nominal at step 2 and 44\%
at step 3. A coupling weaker by 20\% in both angles gives a signal five times smaller
(79\% and 90\% of nominal), and the bond is still at rank 1, with the same margin over
its neighbor. A 20\% change of the $XX+YY$ angle alone is below the floor of the scan, a
score of about 0.14 that does not depend on the gate. In every case the signal is
downstream only: the near end of the bond does not change ($|L|<0.006$).

The scan by itself cannot tell which rotation is wrong, and the reason is in its
observable. The Pauli weight $n(v,t)$ adds the weights of $X$, $Y$ and $Z$ at a site, and
$L$ compares two such sums. A $ZZ$ rotation and an $XX+YY$ rotation differ in which Pauli
matrix they leave on the neighboring site, and that is exactly the information the sum
discards. What remains is how much weight crosses the bond, and when. Accordingly every
error appears in the same place with the same sign, a deficit at the far end of the bond,
and the two single changes add up to the combined one (to 0.009 of 0.233): a $ZZ$ error
and a larger $XX+YY$ error give the same main signal. For the same relative change the
$ZZ$ error is 4.6 times stronger on this bond (0.184 against 0.040), because its angle is
ten times larger; per radian of change the $XX+YY$ angle is the more sensitive one (2.0
against 0.92). The two kinds leave different traces only indirectly and at the level of
one percent: the sites beside the near end of the bond gain weight for a $ZZ$ error
($L\approx-0.01$) and lose it for an $XX+YY$ error ($L\approx+0.007$).

Telling the rotations apart properly needs the weights of $X$, $Y$ and $Z$ separately,
and a quantum computer can provide them. Let $w_P(v)$ be the weight of the strings of
$O(t)$ that carry the Pauli matrix $P$ at site $v$, so that $n=w_X+w_Y+w_Z$ and
$w_I=1-n$. The out-of-time-order correlator with $P$ at $v$,
$F_P=2^{-N}\,\mathrm{Tr}[O(t)\,P_v\,O(t)\,P_v]$, counts with a plus sign the strings that
commute with $P_v$ and with a minus sign those that do not, so
\begin{equation}
w_X=\tfrac14\,(1+F_X-F_Y-F_Z),\qquad
w_Y=\tfrac14\,(1-F_X+F_Y-F_Z),\qquad
w_Z=\tfrac14\,(1-F_X-F_Y+F_Z),
\end{equation}
and $n=\tfrac14\,(3-F_X-F_Y-F_Z)$. The Pauli weight is itself assembled from these three
correlators, so the separated weights come from the same measurements at no extra cost;
the sum is a choice of what to keep. The simulation has the three weights at each site
before adding them. We have not run the scan on them.

Where the bond sits matters more than the kind of error. We repeated the test on the
vertical bond $(6,14)$--$(7,14)$, at the same distance from the same source. The bond is
again at rank 1 with every gate, and the signal is again a deficit at its far end, but the
runner-up is now within 3 to 14\% of the score, where it was at half the score for the
horizontal bond. The runner-up is the horizontal bond that enters the same far site from
the side. That site is off the row of the source, so two shortest paths reach it, and the
scan sees the deficit without being able to tell well which of the two bonds caused it. On
this bond the $XX+YY$ change even scores higher than the $ZZ$ change (0.88 against 0.53),
the opposite of the first bond. Statements about which term is stronger therefore hold
bond by bond, not in general.

Finally we repeated the survey of the 64 bonds for a coupling weaker by 20\%, with both
angles multiplied by 0.8 (Table~\ref{tab:survey}). The scores are five times smaller
(median ratio 0.20), and the bond is at rank 1 for 38 of 64 (59\%), within the first two
for 50 (78\%), and within the first six for 63. Horizontal bonds are found more often than
vertical ones (23 of 29 against 15 of 35). The bond on the edge of the lattice gives no
signal in either survey.

\begin{table}[H]
\centering
\begin{tabular}{lrrrrr}
\toprule
Error on the bond & Rank 1 & Rank 1 or 2 & Rank 3--6 & No signal & Median score \\
\midrule
$ZZ$ removed, $XX{+}YY\times0.8$ & 52 & 63 & 0 & 1 & 5.45 \\
Both angles $\times\,0.8$        & 38 & 50 & 13 & 1 & 0.97 \\
\bottomrule
\end{tabular}
\caption{The same 64 random bonds of the $32\times32$ lattice with two errors. The median
score is over the bonds found at rank 1.}
\label{tab:survey}
\end{table}

\section{Limits and outlook}

Each of the three results comes with a limit, and each limit points to the next piece of
work.

The autocorrelation on $21\times21$ needs a reference at large $\chi$: today the values
at $\chi=40$ to 60 differ by 20\% at late steps. That reference is out of reach of the
node used here. By Eq.~\eqref{eq:memory} the memory grows as $\chi^4$, so $\chi=80$ takes
3.2 times and $\chi=100$ 7.7 times what $\chi=60$ takes, and $\chi=60$ already fills the
three cards. It needs a larger machine, which we do not have access to at present.

The estimate of the Pauli weight is a belief propagation on a lattice with loops, and
three limits remain after this paper. The $\chi$ BP and the $\chi\times\chi$ BP
differ by about a quarter of the mean after a few tens of steps on the two-dimensional
lattices, and we have no exact value there to say which is closer: the strips on which
we can contract exactly are those on which the two agree. Both have more than one
solution, and we follow the right one by continuity from the first step; a restart of a
few messages was enough to lose it, and the estimated total weight is our only check
that a run is still on it. And neither accounts for the loops themselves: where the true
value moves quickly, as on the strip of three rows around step 50, both miss it. The loop
corrections of \cite{chertkov2006loop,evenbly2026loop}, or an estimate that treats a
plaquette as one region, are the natural next step.

The scan places its sources in the Roman manner, a quincunx: two staggered grids of
period 6, so that a wave approaches every bond from two sides. The areas such a placement
leaves in the shade can be computed in advance; on the $32\times32$ lattice they are the
last row and the last column, 30 of the 1984 bonds. They can be lit by a second pass with
a few sources placed for them, run one at a time, as in the aperture method of
\cite{dalberto2026tomography}. The difficulty of that second pass is not the cost but the
weakness of its signal, since one source contributes where the scan has many. The other
open point is the tie between a bond and its neighbor, which decides most of the cases
the scan does not get at rank 1; the separate weights of $X$, $Y$ and $Z$ of
Section~\ref{sec:gates} are the first thing to try there.

\paragraph{Code and data.} The simulator, the program generator, the scripts and the logs
behind every table and figure of this paper are in
\url{https://github.com/AMD-HPC/AI-GPU-Pauli-tensor-network}, under the MIT license. The
notes in that repository record the runs day by day, including the results we withdrew
and the review that prompted the exact contractions of
Section~\ref{sec:cause}.

\paragraph{Trademarks.} AMD, the AMD Arrow logo, AMD Instinct, EPYC, and combinations thereof
are trademarks of Advanced Micro Devices, Inc. Other product names used in this
publication are for identification purposes only and may be trademarks of their
respective owners.

\bibliographystyle{plain}
\bibliography{review}

\appendix
\section{The cost of the two belief propagations on the $11\times11$ lattice}
\label{sec:appcost}

This appendix is a short survey of the last performance detail, the cost of the estimate
of the Pauli weight. It completes Figure~\ref{fig:small}: the same runs, on one card with
the source at the center and 40~steps, for the bond dimensions from 20 to 60, here seen
by their time and by the number of rounds the belief propagation needs.

\begin{figure}[H]
\centering
\includegraphics[width=\linewidth]{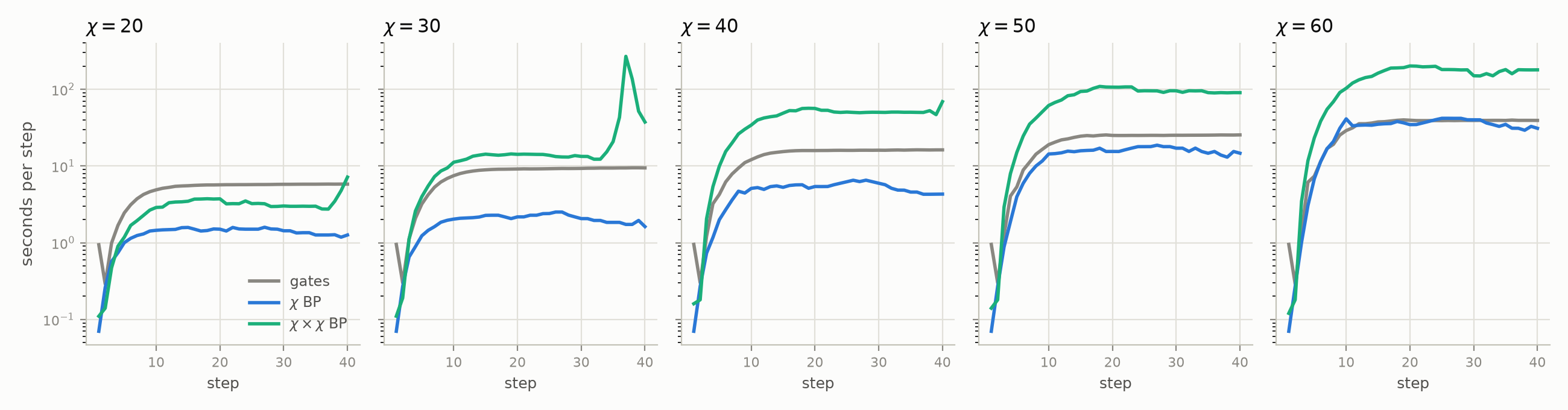}
\caption{$11\times11$ lattice on one card: time of the gates, of the $\chi$ BP and of the
$\chi\times\chi$ BP at every step, one panel per bond dimension. The gates and the
$\chi$ BP run on one stream, the $\chi\times\chi$ BP on three.}
\label{fig:apptime}
\end{figure}

\begin{table}[H]
\centering
\small
\begin{tabular}{rrrrrrrr}
\toprule
 & Gates & \multicolumn{3}{c}{$\chi$ BP} & \multicolumn{3}{c}{$\chi\times\chi$ BP} \\
$\chi$ & s per step & s per step & rounds & most & s per step & rounds & most \\
\midrule
20 & 5.8  & 1.4  & 17 & 19 & 3.1   & 12 & 29 \\
30 & 9.3  & 2.1  & 18 & 22 & 14.2  & 15 & 288 \\
40 & 16.1 & 5.4  & 19 & 25 & 50.2  & 16 & 22 \\
50 & 25.1 & 16.7 & 20 & 24 & 95.3  & 17 & 19 \\
60 & 39.2 & 36.4 & 20 & 33 & 179.3 & 18 & 20 \\
\bottomrule
\end{tabular}
\caption{The runs of Figure~\ref{fig:apptime}. Times and rounds per step are medians over
steps 21 to 40; ``most'' is the largest number of rounds at any of the 40~steps. The
rounds of a step are all those made until no message changes by more than $10^{-5}$,
including the pass before the map is read.}
\label{tab:appcost}
\end{table}

Three things can be read from the figure and the table. The two BPs need about the same
number of rounds, 12 to 20 at an ordinary step, and that number hardly depends on the
bond dimension; the difference in time is the cost of one round. On this lattice the
convergence is quiet: the only slow stretch is at $\chi=30$, steps 36 to 40, where the
$\chi\times\chi$ BP needs up to 288~rounds, and at $\chi=20$ the rounds start to rise at
the last step. The runs stop at step 40, so we cannot say what follows. And the BP grows
faster than the gates. With three streams the $\chi\times\chi$ BP is cheaper than the
gates at $\chi=20$ and 4.6 times dearer at $\chi=60$; the $\chi$ BP, a quarter of the
gates at $\chi=20$, costs as much as they do at $\chi=60$.

The comparison is not on an equal footing, and we say so: only the $\chi\times\chi$ BP
uses concurrent streams here. They make it 2.7, 2.4 and 2.1 times faster at $\chi=20$, 30
and 40, the three bond dimensions at which we ran it both ways, with maps equal to
$10^{-5}$. The messages sent by the sites of one color of a checkerboard do not depend
on each other, which is what lets them run at the same time; the gates gain from streams
in the same way (Section~\ref{sec:perf}), and the $\chi$ BP could.

\end{document}